\documentclass[reprint,amsmath,amssymb,aps,prd,showkeys,superscriptaddress]{revtex4-2}

\usepackage[utf8]{inputenc}
\usepackage{hyperref}
\usepackage{listings}
\usepackage{graphicx}
\usepackage{float}
\usepackage{subfigure}
\usepackage{xcolor}
\usepackage{algorithm}
\usepackage{algpseudocode}
\usepackage{afterpage}
\usepackage[normalem]{ulem}
\usepackage{braket}
\usepackage{placeins}
\usepackage{soul}
\usepackage{mathrsfs}
\usepackage{comment}
\RequirePackage[capitalise]{cleveref}

\hypersetup{
    colorlinks=true,
    linktoc=all,  
    linkcolor=blue, 
    citecolor=blue,
    urlcolor=blue}

\begin{document}

\title{Event-chain Monte Carlo for path-integral quantum mechanics}

\author{Rachel Kane}
\email{Contact author: rachel.kane@warwick.ac.uk}
 \affiliation{School of Engineering, University of Warwick, Coventry CV4 7AL, United Kingdom}

\author{James P. Edwards}
 \affiliation{Mathematical Sciences Department, University of Plymouth, Drake Circus, Plymouth PL4 8AA, United Kingdom}
 
\author{Michael F. Faulkner}
 \affiliation{School of Engineering,  University of Warwick, Coventry CV4 7AL, United Kingdom}

\date{\today} 

\begin{abstract} 
Numerical methods for path-integral quantum mechanics are often based on reversible Markov chains. These techniques provide a route to simulating quantum mechanical systems by generating samples of time-discretised quantum trajectories. This is achieved by discretising time into $N_{\tau}$ intervals, but simulations can break down in the approach to the continuum-time limit due to a divergent correlation length along the resultant time lattice. This makes it increasingly difficult to generate independent trajectories with increasing $N_{\tau}$ -- as characterised by the Metropolis Monte Carlo and Hamiltonian Monte Carlo algorithms requiring, respectively, $\mathcal{O}(N_{\tau}^3)$ and $\mathcal{O}(N_{\tau}^{9/4})$ CPU operations to generate independent samples.  Recent developments in statistical physics and Bayesian computation have led, however, to a new class of non-reversible Monte Carlo algorithms with the capacity to mitigate the divergent correlation length. Here we present one such algorithm, event-chain Monte Carlo, for path-integral quantum mechanics.  We devise a sampling strategy that requires only $\mathcal{O}(N_{\tau}^{3/2})$ CPU operations to generate independent samples when applied to a variety of one-dimensional quantum oscillators.  We discuss our results in the context of non-relativistic quantum mechanics and quantum chemistry.  We conclude by considering the additional structure required to promote our approach from non-relativistic quantum mechanics to the worldline formalism of quantum field theory and discuss the potential of our method to circumvent its well-known undersampling problem at late times.
\end{abstract}

\maketitle
\pagenumbering{arabic}

\section{Introduction} \label{section:intro}

The worldline formalism of quantum field theory is a first-quantised approach based on the path integral over relativistic point-particle trajectories. First developed by Strassler \cite{strassler_field_1992}, based on insights by Feynman \cite{feynman_mathematical_1950} and inspired by the infinite-tension limit of string theory \cite{Bern:1990cu, Bern:1991aq}, it has grown into a powerful alternative to the standard, field-theoretic paradigm~\footnote{For perturbative calculations, it has shown significant calculational efficiency, due to conveniently combining Feynman diagrams related by exchange of external particle legs~\cite{ChrisRev,Schmidt:1993rk,UsRep, 103}, including for open worldlines~\cite{Ahmadiniaz:2020wlm,Ahmadiniaz:2021gsd,fppaper3}. Moreover, the worldline instanton approach ~\cite{Affleck:1981bma,Dunne:2005sx,Kim:2000un} has shed light on non-perturbative aspects of quantum field theory such as Schwinger pair creation and the exact treatment of electromagnetic background fields~\cite{Shaisultanov:1995tm,Dittrich:2000wz, Schubert:2000yt, McKeon:1994hd, Ahmadiniaz:2015xoa, Ahmad:2016vvw, Martin:2003gb, Edwards:2018vjd, Ahmadiniaz:2023jwd, MishaLow, Ahumada:2025dyc, AntonPlane, Copinger:2023ctz, Copinger:2024twl, Edwards:2021uif}.}. Computationally it offers an alternative numerical method for simulating processes in quantum field theory (distinct from, e.g. lattice QFT \cite{PhysRevLett.92.022001, RevModPhys.82.1349, Davies:2002cx,Endrodi:2024cqn}) and has had particular success in producing high-quality results in the context of quantum fields exposed to strong electromagnetic backgrounds~\cite{Gies_Langfeld_2001, Gies:2001tj} and simulations of the Casimir effect~\cite{gies_casimir_2003,gies_worldline_2006,schubert_qed_2007,mackrory_pathwise_2024}. This is achieved by generating samples of quantum trajectories without discretising the target space in which they are embedded, thus retaining the physical symmetries of the field theory (e.g. Lorentz or chiral symmetry). 

This by now well-established \emph{loop-cloud} method, also known as \emph{worldline numerics} or \emph{worldline Monte Carlo}, generates particle trajectories by simulating Brownian bridges based on the free point-particle (classical) action~\cite{Gies_Langfeld_2001}. This creates completely independent samples that can be used to probe the quantum system and its interactions. At the expense of being specially adapted to the system at hand, the use of the free action attains universality of application, but the accuracy of the method is prone to breaking down at late times due to the difference between the free and full actions. Recent advances have begun to alleviate this problem of \emph{undersampling}~\cite{Ahumada_Edwards_2023}, but there is clear scope for developing or improving methods that account
for the full action when generating the trajectories. 

\par The worldline formalism maps the path integral over (relativistic) point-particle trajectories to quantities in quantum field theory by integrating over the total time of propagation of the trajectories.  Importantly for the present context, recent work has adapted the loop-cloud method to simulate non-relativistic quantum mechanical systems~\cite{edwards_applications_2019}, including to the multi-particle case as it naturally appears in a condensed-matter setting \cite{Ahumada:2025poa}. The framework uses the quantum mechanical (Feynman) propagator expressed as a functional integral over all possible quantum trajectories between the initial $x_{\rm i}$ and final $x_{\rm f}$ configurations (positions) of the system:
\begin{equation}
    K(x_{\rm f}, x_{\rm i}; T) = \int_{x(0) = x_{\rm i}}^{x(T) = x_{\rm f}}\hspace{-2em} \mathscr{D}x(t) \, e^{i S[x(t)] / \hbar} .
    \label{eq:ContPropagator}
\end{equation}
Here, each trajectory $x\!: [0, T] \to \mathbb{R}^{D}$ is parametrised by $t \in [0, T]$ and weighted by the complex phase factor $\exp(iS[x(t)] / \hbar)$, with $S[x(t)]$ the full (classical) action along trajectory $x(t)$, $T$ the global time of propagation, $\hbar$ the Planck constant, $D$ the dimensionality of the position space and $\mathscr{D}x(t)$ the measure over all possible trajectories (this becomes well defined in the imaginary-time path integral -- see Appendix~\ref{app:PathIntegralQM}).  The action is typically given by $S[x] = \int_{0}^{T} dt \, \big[m \dot{x}^{2} / 2 - V(x)\big]$ where $m$ is the mass of the particle and $V$ is the potential energy~\footnote{The quantum Hamiltonian would take the separable form $\hat{H} = \hat{p}^{2} / (2m) + V(\hat{x})$ in the Hamiltonian formalism (which is related to this Lagrangian representation by a Legendre transform)}.

\par A particular advantage of this path-integral approach is that further mathematical manipulations allow Monte Carlo methods from classical statistical physics to be used to sample from the space of trajectories, and so approximate the functional integral with suitably representative trajectories. This has traditionally been approached by sampling based on the full action, as has been applied to great effect in both theoretical physics~\cite{Creutz_Freedman_1981} and quantum chemistry~\cite{Car1985UnifiedApproach,Marx1996AbInitioPIMD}. This is achieved by discretising $t$ and then performing a Wick rotation to imaginary (or \emph{Euclidean}) time $\tau = it$. After this,
quantum expectations are re-expressed as expectation values with respect to a well-defined probability distribution $\pi(\mathbf{x}) \propto \exp(-S_E[\mathbf{x}] / \hbar)$ for suitably chosen $V(x)$, and where $S_E[\mathbf{x}]$ is the Euclidean analogue of the full action along the time-discretised trajectory $\mathbf{x}$. This process has the effect of mapping the quantum trajectories to an auxiliary system of $N_{\tau}$ classical particles that interact along the Euclidean time dimension, where each particle represents a `time slice' through the current trajectory. $T = N_{\tau}\delta\tau$ then becomes the total Euclidean time with $\delta\tau > 0$ the time discretisation, and $\pi(\mathbf{x})$ becomes the Boltzmann probability distribution over the trajectories with normalising constant given by the time-discretised Euclidean analogue of the propagator (defined in Appendix~\ref{app:PathIntegralQM}).  The continuum-time limit -- defined as the limit in which $\delta\tau \to 0$ with $T$ fixed -- then recovers experimental predictions on the original continuum.

\par The path-integral trajectories may be Monte Carlo sampled via two main approaches. The first is the aforementioned adaptation of the loop-cloud method to non-relativistic quantum mechanics~\cite{edwards_applications_2019}. The second -- and the focus of this work -- 
constructs a Markov chain of trajectories, where the transitions between trajectories ensure convergence on $\pi(\mathbf{x})$~\cite{Creutz_Freedman_1981}. These Markov chain Monte Carlo (MCMC) techniques circumvent the undersampling problem because they account for the full action by sampling $\pi(\mathbf{x})$ directly. They have proved successful in a variety of path-integral scenarios, including the original application to the quantum harmonic and anharmonic oscillators~\cite{Creutz_Freedman_1981,westbroek_users_2018,mittal_path_2020} and various lattice gauge theories~\cite{PhysRevLett.42.1390,PhysRevD.20.1915,PhysRevD.21.3360}. The original formulation of these MCMC methods is based, however, on the random-walk Metropolis algorithm~\cite{Creutz_Freedman_1981}, which breaks down in the continuum-time limit due to the phenomenon of \textit{critical slowing down}~\cite{westbroek_users_2018,mittal_path_2020}.  The algorithm attempts to perturb the position of a randomly chosen auxiliary classical particle at each iteration of the Markov chain, but this traps the system in reduced regions of the state space on long periods of simulation time because the correlation length diverges linearly with $N_\tau$ along the time dimension. This is typically characterised by an $\mathcal{O}(N_\tau^{z + 1})$ \emph{integrated autocorrelation time} (IACT) with $z \approx 2$ for the slowest macroscopic observable (e.g. the IACT of the mean position of the quantum harmonic oscillator obeys this scaling law~\cite{westbroek_users_2018}). This leads to highly correlated samples of the trajectories and the method failing to predict known theoretical values of key quantum expectations at large $N_{\tau}$~\cite{westbroek_users_2018}. More precisely, the \emph{computational effort} for generating independent samples (the inverse of sampling efficiency) is approximately $\mathcal{O}(N_\tau^3)$ for the QHO.
 
\par Recent decades have seen significant development of the molecular-dynamics~\cite{Alder1957PhaseTransition} and Hamiltonian Monte Carlo (HMC)~\cite{Duane1987HybridMonteCarlo} algorithms for path-integral quantum mechanics -- in particular in computational chemistry~\cite{Car1985UnifiedApproach,Marx1996AbInitioPIMD}. These deterministic alternatives target $\pi(\mathbf{x})$ by simulating the Newtonian dynamics of the auxiliary system of classical particles.
This leads to much improved sampling efficiency, with HMC achieving an $\mathcal{O}(N_\tau^{5/4})$ computational effort for Gaussian free fields~\cite{Kennedy2001CostOfTheGeneralisedHMC}.  This accounts for the $\mathcal{O}(N_\tau^{1/4})$ scaling of the leapfrog integrator and translates to an $\mathcal{O}(N_\tau^{9/4})$ computational effort for the quantum harmonic oscillator after incorporating its $\mathcal{O}(N_\tau)$ lattice correlation length and assuming $z \approx 1$ as in the $N$-particle harmonic chain in statistical physics, where HMC similarly has an $\mathcal{O}(N^{9/4})$ computational effort~\cite{Neal2011MCMCUsingHamiltonian,Beskos2013OptimalTuning,Krauth2024HMCvsECMC}. The application of free ring polymers in path-integral molecular dynamics uses fast Fourier transforms (FFTs) to reduce this to $\mathcal{O}(N_\tau \log N_\tau)$~\cite{Tuckerman1993EfficientMolecularDynamics,Ceriotti2010EfficientStochasticThermostatting}, but the FFT introduces an additional approximation and dealing with large numbers of interacting quantum particles remains a challenge. Elsewhere, HMC has been developed for fermionic models in quantum field theory, which showcases further advantages of using MCMC to sample path-integral trajectories with the full action~\cite{Dunne_Gies_Klingmuller_Langfeld_2009}.  Specifically, use of the full action means that both the number of trajectories and the granularity of the Euclidean time discretisation required for accurate sampling are orders of magnitude smaller than for the loop-cloud method.

\par A new class of deterministic Monte Carlo algorithms provides, however, an alternative to the Newtonian-based dynamics of HMC and MD~\cite{Bernard2009EventChain,Peters2012RejectionFreeMonteCarlo,Michel2014GeneralizedEventChain,BouchardCote2018BPS,Bierkens2019TheZigZagProcess}. These non-reversible Markov processes have attracted much interest in both statistical physics and Bayesian computation.  In particular, event-chain Monte Carlo (ECMC)~\cite{Bernard2009EventChain,Peters2012RejectionFreeMonteCarlo,Michel2014GeneralizedEventChain} has been applied to a broad array of problems in the physical sciences~\cite{isobe_hard-sphere_2015, kampmann_event-chain_2021, michel_event-chain_2015}, including bosonised quantum spin chains~\cite{bouverot-dupuis_bosonized_2025} and lattice QCD~\cite{blossier_event-chain_2026}.  It advances a single active particle at some fixed velocity until a random event occurs based on the current system configuration, following which a new active particle and velocity take over. This results in an $\mathcal{O}(N^{3/2})$ computational effort when optimally configured for a broad class of 1D classical models of $N$ short-range interacting particles~\cite{lei_event-chain_2019,gulliford_optimal_2026}, which is achieved via collective particle dynamics that relax local density variations on fast timescales.  Most importantly, the fact that ECMC is not constrained by Newtonian dynamics provides significant freedom to design bespoke sampling strategies for the problem in hand.  This is central to the efficient collective particle dynamics, but can also be exploited to alleviate the challenge of long-range interactions via the concepts of factorisation and subsampling~\cite{Kapfer2016Cell-vetoMCAlgorithm,Faulkner2018AllAtomComputations}.

Here we exploit these recent advances to  develop ECMC for fast, accurate estimations of quantum expectations in path-integral quantum mechanics. Our framework leverages the strong coupling induced by the free action to generate collective particle dynamics that relax local density variations on fast timescales.  In particular, we present a sampling strategy that alleviates critical slowing down, by achieving an $\mathcal{O}(N_\tau^{3/2})$ computational effort for the quantum harmonic and anharmonic oscillators. This corresponds to $\mathcal{O}(N_\tau^{3/4})$ and $\mathcal{O}(N_\tau^{3/2})$ improvements in sampling efficiency when compared with the HMC and Metropolis approaches -- and creates future opportunities for worldline quantum field theory by addressing both undersampling and critical slowing down in path-integral quantum mechanics. This framework additionally provides the foundations for circumventing the FFT of the ring-polymer method, as well as dealing with large numbers of interacting quantum particles at significantly reduced computational cost.

\par The article is organised as follows. In \cref{section:path_integral_qm}, we briefly outline path-integral quantum mechanics and Metropolis Monte Carlo before introducing our framework of ECMC for path-integral quantum mechanics. In \cref{section:numerical_benchmarking}, we present numerical evidence supporting the correctness of our method, before characterising its performance improvements in terms of critical slowing down. This is achieved by analysing both the computational effort at equilibrium and the dynamics of simulations started far from equilibrium. In \cref{section:discussion}, we discuss the impact of our results on non-relativistic quantum mechanics and quantum chemistry, before looking to future opportunities in worldline quantum field theory.

\section{Framework}\label{section:path_integral_qm}

\label{section:comp}

\subsection{Path-integral quantum mechanics}\label{section:path}

We start by considering the position basis $\big\{ \ket{x} \big\}$ appropriate for the quantum mechanical Hilbert space of a scalar quantum particle (without loss of generality, we assume a one-dimensional differentiable position space $\mathcal{S}$ which we set to $\mathbb{R}$ in this paper)~\footnote{As usual, the identity operator decomposes as $\mathbb{I} = \int dx \, \ket{x} \bra{x}$ and we choose to normalise the states as $\langle x | x' \rangle = \delta(x - x')$. We note that spin degrees of freedom would also, eventually, need to be included in a physically realistic scenario. This presents its own sampling challenges and is beyond the scope of this paper, but see, e.g. \cite{CreutzVarious}.}. The path integral in \cref{eq:ContPropagator} is then the probability amplitude for the particle to transition from initial position state $\ket{x_{\rm i}}$ at time $t = t_{\rm i}$ to final position state $\ket{x_{\rm f}}$ at time $t = t_{\rm f}$:
\begin{equation}
    K(x_{\rm f}, x_{\rm i}; T) = \big \langle x_{\rm f} \big| e^{-i\hat{H} T/\hbar} \big| x_{\rm i}\big\rangle ,
\end{equation}
where $T = t_{\rm f} - t_{\rm i}$ is the propagation time. More generally,
the expected value of some observable $f(x(t))$ measured at time $t' \in (t_{\rm i}, t_{\rm f})$ during that evolution is given in operator notation by 
\begin{align} 
    \langle f(x(t')) \rangle := \frac{\bra{x_{\rm f}}e^{-i\hat{H} (t_{\rm f} - t')/\hbar} f(x(t')) e^{-i\hat{H} (t' - t_{\rm i})/\hbar} \ket{x_{\rm i}}}{\bra{x_{\rm f}}e^{-i\hat{H} (t_{\rm f} - t_{\rm i})/\hbar} \ket{x_{\rm i}}} ,
\end{align}
which generalises to observables measured at multiple times along the trajectory. Upon setting $x_{\rm i} = x_{\rm f}$ and integrating over all possible $x_{\rm i} = x_{\rm f}$, this quantity becomes the \emph{quantum expectation} over the propagation time $T$. In Appendix~\ref{app:PathIntegralQM} we present its time-discretised path-integral representation. We divide the time parameter into $N_{\tau}$ intervals of length $\delta t$ and then perform a Wick rotation to imaginary (``Euclidean'') time $\tau := it$ to transform to the time-discretised Euclidean quantum expectation 
\begin{align} 
    \langle f(x_j) \rangle_{\rm E}
    = \int f(x_j) \pi(\mathbf{x}) d\mathbf{x} 
    \label{eq:EuclideanExpectation}
\end{align}
of $f$ at Euclidean time $\tau = \tau_j$ for any $j \in \mathcal{T}$.  Here, $\mathcal{T}$ is the \emph{time lattice} (defined as the set $\{0, \dots, N_\tau - 1 \}$ with toroidal topology), $x_j := x(\tau_j/i)$ is the position at Euclidean time $\tau_j = i(t_{\rm i} + j \delta t)$ with $j$ indexed from $0$ to  $N_{\tau} - 1$, $\mathbf{x} := (x_0, \dots , x_{N_\tau - 1})$ is the $N_\tau$-dimensional positions vector, and we define the Boltzmann probability distribution $\pi(\mathbf{x}) \propto \exp \left( -S_E[\mathbf{x}] / \hbar \right)$ with the time-discretised Euclidean action 
\begin{align}
    \label{eqn:EuclideanAction}
    S_E[\mathbf{x}] := \sum_{j \in \mathcal{T}} \left[\frac{m}{2\delta\tau} (x_{j + 1} - x_j)^2 + V(x_j)\delta\tau \right]
\end{align}
over closed trajectories, with $\delta\tau := i\delta t$ the \emph{Euclidean time step}.  We note that despite this discretisation of Euclidean time, there is no discretisation of position space ($\mathbb{R}$ in this case) in contrast with lattice QFT. 

For a general potential energy $V(x)$, the integrals defined by \cref{eq:EuclideanExpectation} may be impossible or computationally unfeasible. For suitably chosen $V(x)$, however, the Boltzmann distribution $\pi(\mathbf{x})$ is a well-defined probability distribution over the trajectories, and we have mapped from the single quantum particle to the auxiliary system of $N_\tau$ interacting classical particles described in Section~\ref{section:intro}. These can be interpreted as ``copies'' of the same quantum particle at different discretised points on the $\tau$ axis.  Interactions between the auxiliary classical particles are generated by the \emph{kinetic action} $S_K := \sum_j m (x_{j + 1} - x_j)^2 / (2\delta\tau)$ (i.e. the free action) which induces critical slowing down when strong compared with the \emph{potential action} $S_V := \sum_j V(x_j)\delta\tau$. In addition, for some time-independent observable $f$, $\langle f \rangle_{\rm E}$ converges on the corresponding physical quantum expectation in the continuum-time limit. We may therefore use MCMC methods to numerically estimate time-independent quantum expectation values by drawing samples from $\pi(\mathbf{x})$. In the remainder, `particle' refers to one of the $N_\tau$ auxiliary classical particles and we introduce the lower length scale $r_0 := \sqrt{\hbar \delta \tau / m}$ based on the kinetic action.

\begin{figure*}[t!]
    \centering
\includegraphics[width=0.9\textwidth]{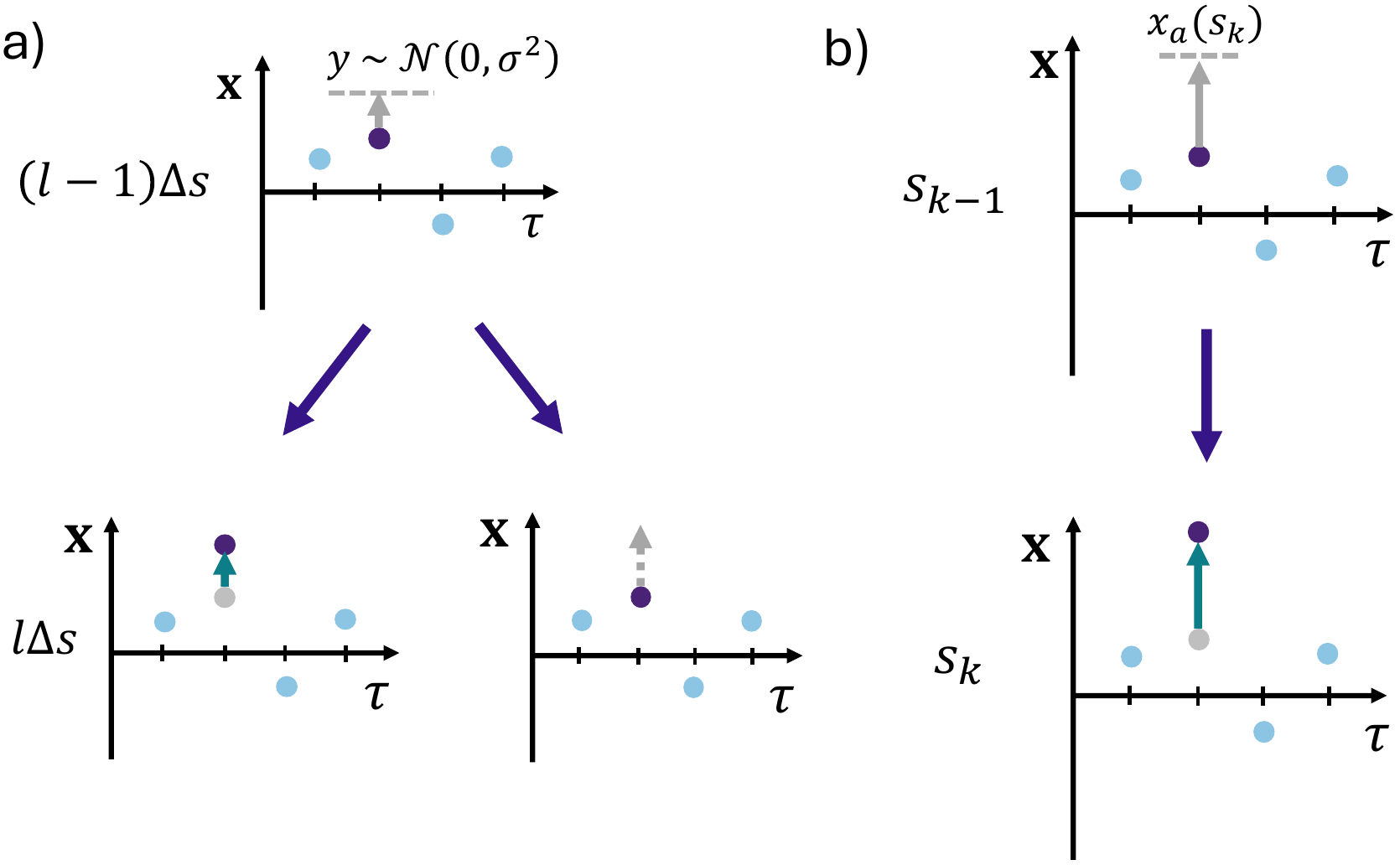}
    \caption{a) A Metropolis step performed at site $a$. The proposed move is either accepted and the particle moves to position $x_a+y$ (bottom left) or rejected and the particle remains at its current position (bottom right). b) Evolution of the active particle (i.e. its position $x_a$) between two ECMC events at MC times $s_{k-1}$ and $s_k$. The dynamics are deterministic until the event time $s_{k}$ is reached.}
    \label{fig:Metropolis_ECMC}
\end{figure*}

\subsection{Metropolis Monte Carlo}

Traditional approaches to MCMC for path-integral quantum mechanics~\cite{Creutz_Freedman_1981,westbroek_users_2018,mittal_path_2020} use the random-walk Metropolis algorithm to generate a Markov chain of trajectories $\mathbf{x}_0, \mathbf{x}_1, \mathbf{x}_2, \dots$, with $\mathbf{x}_0$ some initial configuration. This is a discrete-time stochastic process that satisfies the Markov property 
\begin{align} 
    \mathcal{P}(\mathbf{x}_l = \mathbf{y}_l | \mathbf{x}_{l-1} = \mathbf{y}_{l-1}, \dots , & \mathbf{x}_0 = \mathbf{y}_0) = \nonumber\\
    & \mathcal{P}(\mathbf{x}_l = \mathbf{y}_l | \mathbf{x}_{l-1} = \mathbf{y}_{l-1}) 
\end{align}
for all $l = 1, 2, \dots$, i.e. the next state in the chain is a function only of the current state, and with $\mathcal{P}(\mathbf{y} | \mathbf{y}')$ the transition kernel between states $\mathbf{y}'$ and $\mathbf{y}$.  Rather than simulating physical dynamics, the goal is to construct a Markov chain that converges on the stationary distribution $\pi(\mathbf{x})$. Metropolis Monte Carlo (MC) achieves this as follows.  
Trajectory $\mathbf{x}_{l + 1}$ is generated from $\mathbf{x}_l$ by selecting some particle $a \in \mathcal{T}$ with uniform probability. The algorithm then samples some noise $y$ from a symmetric distribution (we choose $y \sim \mathcal{N} (0, \sigma^2)$ for some variance $\sigma^2$) and constructs the candidate configuration $\mathbf{x}^* = (x_{0,l}, \dots , x_{a, l} + y, \dots , x_{N_\tau - 1,l})$ by applying the noise to the position of particle $a$. The candidate configuration $\mathbf{x}^*$ is accepted (i.e. $\mathbf{x}_{l + 1}$ is set to $\mathbf{x}^*$) with probability
\begin{equation} \label{eqn:metrop}
    \mathcal{A} (\mathbf{x}^* | \mathbf{x}_l) = \min\left(1, \frac{\pi(\mathbf{x}^*)}{\pi(\mathbf{x}_l)} \right) ;
\end{equation}
otherwise $\mathbf{x}_{l + 1} = \mathbf{x}_l$.  This amounts to accepting $\mathbf{x}^*$ with probability $\min \left[ 1, \exp \left( -\Delta S_E(\mathbf{x}^* | \mathbf{x}_l) / \hbar \right) \right]$, where $\Delta S_E(\mathbf{x}^* | \mathbf{x}_l) := S_E[\mathbf{x}^*] - S_E[\mathbf{x}_l]$ is the proposed change in the time-discretised Euclidean action $S_E(\mathbf{x})$.  Fig.~\ref{fig:Metropolis_ECMC}(a) demonstrates this accept/reject process. For analysis of algorithm performance in \cref{section:numerical_benchmarking}, we define the Metropolis MC time step $\Delta s > 0$ between adjacent states in the Markov chain.  State $l$ then occurs at MC time $s = l\Delta s$.  When estimating quantum expectations in this work, we iterate through the time lattice $\mathcal{T}$ at random (sampling without replacement) and apply a Metropolis proposal to each corresponding lattice site.  This defines a \emph{Metropolis sweep}.  We draw samples after each Metropolis sweep and then rescale MC time accordingly. For any MC sampling procedure, the \emph{MC sample mean} of $f$ is defined as 
\begin{equation}
    \langle f \rangle_{{\rm MC},n} := \frac{1}{n} \sum _{l=1}^n f({\bf x}_l) 
\end{equation}
for a sample size of $n$, and $\langle f \rangle_{{\rm MC},n} \to \langle f \rangle_{\rm E}$ as $n \to \infty$.

\par The Metropolis MC algorithm converges on the stationary distribution $\pi(\mathbf{x})$ because it satisfies the detailed-balance condition 
\begin{align} \label{eqn:detailed_balance}
    \pi(\mathbf{y}) \mathcal{P}(\mathbf{x}_l = \mathbf{y}' | \mathbf{x}_{l-1}  & = \mathbf{y}) = \pi(\mathbf{y}') \mathcal{P}(\mathbf{x}_l = \mathbf{y} | \mathbf{x}_{l-1} = \mathbf{y}') 
\end{align}
for all $l = 1, 2, \dots$ (as well as the fairly straightforward conditions of aperiodicity and irreducibility).  The detailed-balance condition defines a reversible Markov chain.  On a discrete state space, it amounts to the probability of starting in state $\mathbf{y}'$ and transitioning to state $\mathbf{y}$ being equal to the probability of starting in state $\mathbf{y}$ and transitioning to state $\mathbf{y}'$. An analogous interpretation in terms of probability densities applies to our continuous state space.  
\par Despite its examples of success in path-integral quantum mechanics, Metropolis MC suffers from a significant drawback. Its samples become strongly correlated in the continuum-time limit, corresponding to an increasingly large number of redundant samples with increasing $N_\tau$. In the following subsection, we describe our approach which significantly alleviates this problem.

\subsection{Event-chain Monte Carlo}
\label{section:irreversible}
We do not have to restrict ourselves to algorithms that use reversible Markov chains. ECMC instead constructs a continuous-time non-reversible Markov process to target the differentiable Boltzmann distribution $\pi(\mathbf{x})$ of a system of $N_\tau$ particles~\cite{Bernard2009EventChain,Peters2012RejectionFreeMonteCarlo,Michel2014GeneralizedEventChain}. It is characterised by the \emph{augmented state}, which consists of the \emph{active-particle index} $a(s) = 0, 1, \dots , N_\tau - 1$; the \emph{active-particle velocity} $v(s) = \pm \widetilde{v}_0$; and the positions vector ${\bf x}(s)$ at Monte Carlo time $s$ ($a(s)$ denotes the current active particle and $\widetilde{v}_0 > 0$ is a fixed \emph{speed}).  All non-active particles are stationary and the system evolves with constant $a$ and $v$ until an {\em event} occurs at some random \emph{event time} $s_k > 0$.
\par In \emph{non-factorised ECMC}, this is the next event of a nonhomogeneous Poisson process with \emph{event rate} 
\begin{equation}\label{eq:NonFactorisedEventRate}
    \lambda(s) = \max \left[ 0, -v(s) \partial_{x_{a(s)}} \ln \pi(\mathbf{x}(s)) \right] .
\end{equation}
Following this, particle $j \in \{0, \dots, N_\tau - 1\}$ and velocity $v = \pm \widetilde{v}_0$ take over as the next active particle and velocity respectively, with \emph{lifting probability} $\lambda_{\rm lift}({\bf x}(s_k), j, v) \propto \max(0, v\partial_{x_j} \ln \pi(\mathbf{x}(s_k)))$. The system repeats this process, evolving with this new $a$ and $v$ until the next event time $s_{k+1} > s_k$ ($k = 0, 1, \dots$). \cref{fig:Metropolis_ECMC}(b) depicts the position-space dynamics of non-factorised ECMC between two events. The overall process breaks detailed balance on the original state space $\mathcal{S}^{N_\tau}$, but Appendix~\ref{app:ECMCstationarity} shows how this combination of event rate and lifting probability ensures stationarity
with respect to the joint distribution of the augmented state space $\mathcal{S}^{N_\tau} \times \mathcal{V} \times \mathcal{T}$, where $\mathcal{V} = \{ -\widetilde{v}_0, \widetilde{v}_0\}$ is the \emph{velocity space} and the time lattice $\mathcal{T}$ becomes the space of possible active particles~\cite{Andrieu2021PeskunTierneyOrdering,Monemvassitis2023PDMPCharacterisation,Faulkner2024SamplingAlgorithms}.  

\par
\begin{figure}
    \centering
    \includegraphics[width=0.8\linewidth]{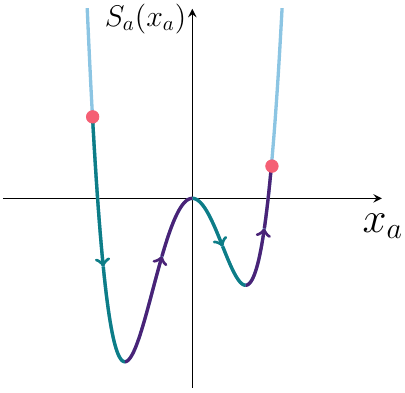}
    \caption{Schematic of the action landscape for a particle advancing under ECMC. The single-particle action $S_a(x_a) := \sum_{j = a \pm 1} S_K^{aj}(x_a - x_j) + S_V^a(x_a)$ depends on both its position $x_a$ and the fixed state of the rest of the system. The teal arrows represent the portions of the movement that are `downhill' on the action landscape, and the purple ones represent the `uphill' sections. The particle can move downhill freely, but it must use up its `action budget' $-\hbar \ln \Upsilon$ (see \cref{eqn:ecmc_event_equation}) in order to move uphill, which limits its total uphill motion.}
    \label{fig:uphill}
\end{figure}

 Each event time $s_k$ is sampled by inverting 
\begin{equation}\label{eqn:ecmc_event_equation}
   - \hbar \ln \Upsilon = \int_{s_{k-1}}^{s_k} \max \left[ 0, v(s) \partial_{x_{a(s)}} S_E(\mathbf{x}(s)) \right] ds ,
\end{equation}
where $s_0 = 0$ and $\Upsilon \sim \mathcal{U}(0,1)$. It is helpful to interpret $-\hbar \ln \Upsilon$ as the uphill motion on the action landscape between events, in analogy with the Metropolis acceptance probability of \cref{eqn:metrop} allowing free downhill motion on the action landscape. \cref{fig:uphill} presents a schematic of the action $S_a(x_a)$ at site $a$, depending on both the fixed state of the rest of the system and the changing value of $x_a$. Unlike in the Metropolis case, where a sample is drawn after every $N_\tau$ iterations, a sample of the quantum expectation is drawn every $d/\widetilde{v}_0$ units of Monte Carlo time, where we set the \emph{sampling distance} $d$ to be a fixed $\mathcal{O}(1)$ value.

\begin{figure*}[t!]
    \centering
    \includegraphics[width=\linewidth]{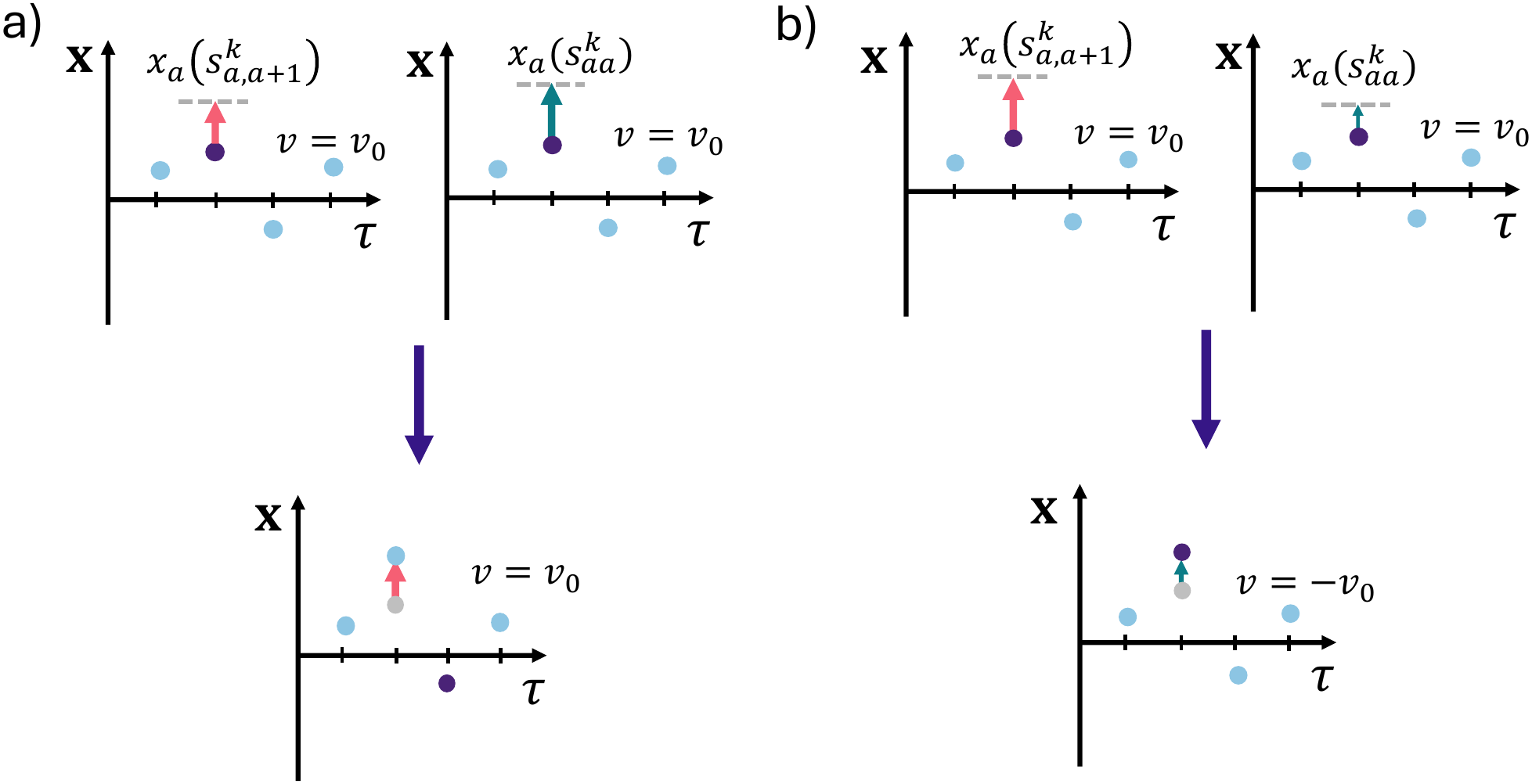}
    \caption{A factorised ECMC move under asymmetric lifting. Event times are sampled with both the kinetic (\cref{eqn:kinetic_event}) and potential (\cref{eqn:potential_event}) event rates. The corresponding positions, $x(s_{a,a+1}^k)$ and $x(s_{aa}^k)$, are calculated; the one corresponding to the shortest distance travelled defines the event and the active particle moves this distance. a) An example of the kinetic action producing a shorter distance. The active particle advances to $x_a(s^k_{a, a+1})$ and particle $a + 1$ subsequently becomes active. b) An example of the potential action producing a shorter distance. The active particle advances to $x_a(s^k_{aa})$ and remains active with $v \mapsto -v$.}
    \label{fig:factorisation}
\end{figure*}

Each particle contributes at least two terms to the total action.  As a result, it is not possible to invert \cref{eqn:ecmc_event_equation} analytically. Our method instead independently samples one \emph{kinetic event time} $s^k_{aj}$ for each particle $j = a \pm 1$ by inverting \cref{eqn:ecmc_event_equation} with $S_E$ and $s_k$ replaced with the \emph{pairwise kinetic action} $S_K^{aj}(x_a - x_j) := m(x_a - x_j)^2 / (2\delta\tau)$ and $s^k_{aj}$, respectively. In addition, for models describing a single quantum particle, it samples a single \emph{potential event time} $s^k_{aa}$ by inverting \cref{eqn:ecmc_event_equation} with $S_E$ and $s_k$ analogously replaced with the \emph{single-particle potential action} $S_V^a(x_a) := V(x_a)\delta\tau$ and $s^k_{aa}$, respectively. Our method samples one potential event per quantum particle for more general models. The next event time and \emph{vetoing particle} are then $s_k = \min(s^k_{aj})$ and $w = \text{arg}\min_j s^k_{aj}$, respectively.  This defines a new stochastic process with pairwise \emph{kinetic event rates} 
\begin{equation} \label{eqn:kinetic_event}
\lambda_K^{ij} =
\frac{1}{\hbar} \max(0, v \partial_a S_K^{ij}(x_i - x_j)) 
\end{equation}
and \emph{potential event rate} 
\begin{equation} \label{eqn:potential_event}
\lambda_V =
\frac{1}{\hbar} \max(0, v \partial_a S_V^a(x_a)) ,
\end{equation}
with the $s$ dependence now implicit.  This exploits the fact that we can write the Boltzmann distribution as the product $\pi \propto \prod_{i}\exp(-S_K^{i,i+1} / \hbar) \prod_{i}\exp(-S_V^i / \hbar)$ and applies the theory of independent Poisson processes to sample one event for each factor $\exp(-S_K^{i,i+1} / \hbar)$ and one event for each factor $\exp(-S_V^i / \hbar)$. This defines the \emph{factorisation scheme} and \cref{fig:factorisation} depicts the overall process, which we call \emph{factorised ECMC}.

\par The process of selecting the next active particle and velocity following an event defines the \emph{lifting scheme}.  For example, particle $i \in \mathcal{T}$ and velocity $v = \pm \widetilde{v}_0$ take over as the next active particle and velocity with lifting probability $\lambda_{\rm lift}({\bf x}(s_k), j, v) \propto \max(0, v\partial_{x_j} \ln \pi(\mathbf{x}(s_k)))$ for the non-factorised process with event rate given by \cref{eq:NonFactorisedEventRate}.  This allows any particle to take over following an event, which leads to significantly suboptimal sampling efficiency in the case of the 1D harmonic chain as it does not induce efficient collective particle dynamics \cite{gulliford_optimal_2026}.  For the factorised process, by contrast, only particles involved in the factor that induced the event can be selected as the next active particle.  The lifting scheme can then be designed to induce efficient collective particle dynamics and significantly superior sampling efficiency.  

\par
\begin{figure}
    \centering
\includegraphics[width=\linewidth]{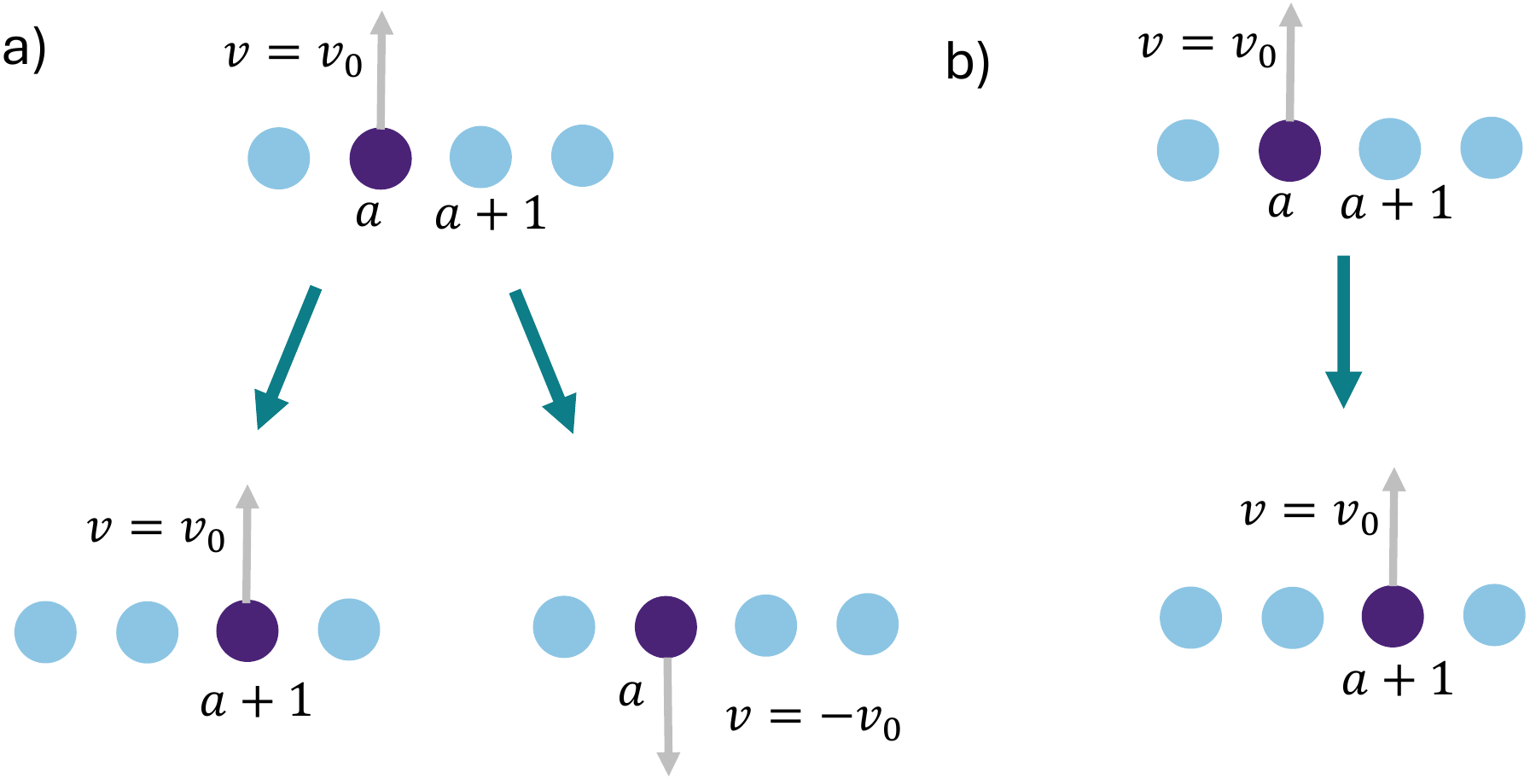}
    \caption{The lifting processes for ECMC. (a) Symmetric lifting. The active-particle index either remains at site $a$ or moves to the veto site, here $a+1$, each with equal probability. The direction of motion changes ($v \mapsto -v$) if the active-particle index does not change. (b) Asymmetric lifting. The active-particle index moves to the veto site, and $v \mapsto v$, with probability one.}
    \label{fig:lifting}
\end{figure}

 For path-integral ECMC, we present two key lifting schemes following kinetic events (potential events involve a single particle, meaning that $(a, v) \mapsto (a, -v)$ with probability one). \emph{Symmetric lifting} sets $(a, v) \mapsto (w, v)$ or $(a, v) \mapsto (a, -v)$, each with equal probability (which follows from applying the lifting scheme of the non-factorised process to particles $a$ and $w$ only and then using $\max(0, -v\partial_{x_w} S_K^{aw}(x_a - x_w) = \max(0, v\partial_{x_a} S_K^{aw}(x_a - x_w)$).  
\emph{Asymmetric lifting} instead sets $(a, v) \mapsto (w, v)$ with probability one, i.e. the active particle always changes and the velocity is fixed. This breaks \emph{velocity symmetry} at kinetic events, which  minimises diffusive behaviour on the state space (and supports optimal ECMC efficiency when applied analogously to statistical-physics models on the torus) \cite{gulliford_optimal_2026}. \cref{fig:lifting} depicts both lifting schemes. For each lifting scheme, stationarity of the overall process follows by applying linearity of the action (with respect to each $S_K^{ij}$ and $S_V^i$) to the stationarity condition of non-factorised ECMC (see Appendix~\ref{app:ECMCstationarity}). Unless specified, all ECMC results presented in this work are for ECMC with the asymmetric lifting scheme.

\section{Numerics}\label{section:numerical_benchmarking}
\subsection{Foundational models} \label{section:models} 

We demonstrate the correctness of our ECMC framework against two key foundational models. The quantum harmonic oscillator (QHO) is defined by the potential energy $V(x) = m \omega^2 x^2 / 2$, where $\omega > 0 $ is the frequency of oscillation. This model is essential to method development due to its analytically tractable statistics, meaning that we can compare our numerical results to analytic expectations.

\par The quantum anharmonic oscillator (QAH) provides a more challenging structure. Its potential energy $V(x) = m \omega^2 x^2 / 2 + \tilde{\lambda} x^4$ has a double-well structure when defined with parameters $\tilde{\lambda} > 0$ and $\omega^2 < 0$ (after extending to $\omega^2 \in \mathbb{R}$), leading to a model for studying quantum-mechanical tunnelling. $\tilde{\lambda} < 0$ gives only metastable states in which particles can escape to infinity (the Hamiltonian is unbounded from below), i.e. it does not lead to a well-defined Boltzmann distribution. 

\par We initially analyse each model with the quantum expectation of the mean squared displacement of the quantum-particle position along the trajectory:
\begin{equation}
\label{eqn:x2}
     \overline{ \langle x^2_{j} \rangle }_{\rm E} = \frac{1}{N_\tau} \sum_{j = 1}^{N_{\tau}}\langle x^2_{j} \rangle_{\rm E} .
\end{equation}
For the QHO, this quantum expectation has the known analytical form~\footnote{The continuum-time limit of these functions corresponds to the path-integral calculation $\int_{0}^{T} d\tau\, \langle x^2(\tau)\rangle / T = \coth\big(\omega T
/ 2\big) / (2m \omega) $ where $\langle x^2(\tau)\rangle = G_{\omega}(\tau, \tau)$ for the two-point function $G_\omega(\tau, \tau') = \cosh\big( \omega T (1 / 2 - |\tau - \tau'|) \big) / \big(2m\omega \sinh \big( \omega T / 2 \big) \big)$, up to a normalising factor of $1 / \delta t^{2}$.}~\cite{Creutz_Freedman_1981}
\begin{equation}
\label{eqn:x2}
    \overline{ \langle x^2_{j} \rangle }_{\rm E} = \frac{1}{2 m \omega \left(\delta \tau\right)^2 \sqrt{1 + \left(\omega \delta \tau \right)^2 / 4}} \left(\frac{1 + R^{N_{\tau}}}{1 - R^{N_{\tau}}}\right) ,
\end{equation}
where 
\begin{equation}
    R := 1 + \omega \delta \tau \left(\frac{\omega \delta \tau}{2} - \sqrt{1 + \frac{\left(\omega \delta \tau \right)^2}{4}} \ \right) .
\end{equation}
\par
\begin{figure}
    \centering
\includegraphics[width=\linewidth]{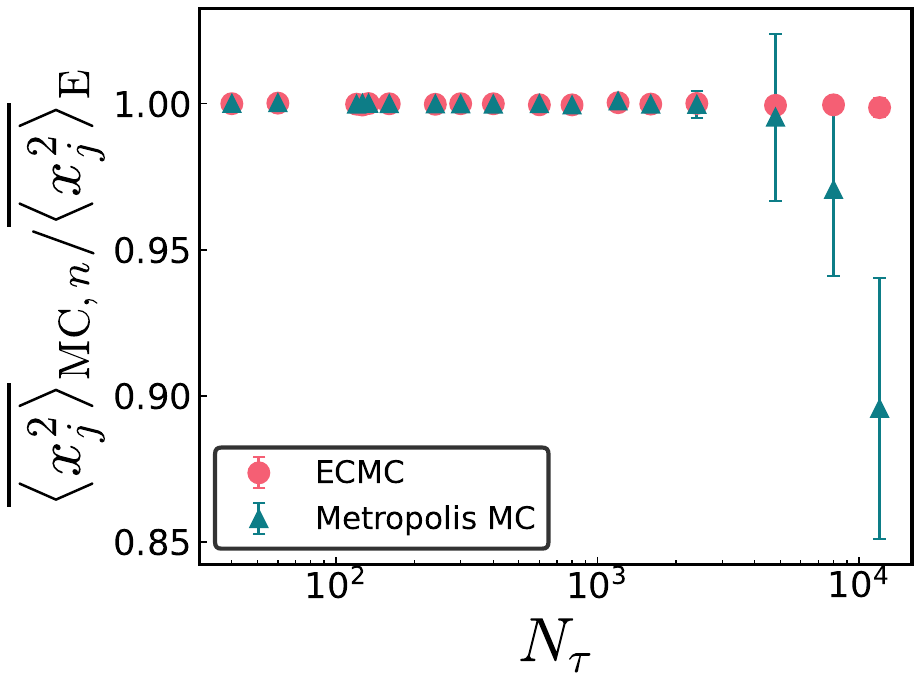}
    \caption{Comparison of Metropolis MC (teal triangles) and ECMC (pink circles) performance at fixed sample size $n = 8\times10^4$. For each method, the plot shows normalised MC estimates of the mean-squared displacement $\overline{ \langle x^2_{j} \rangle}_{{\rm MC},n} / \overline{ \langle x^2_{j} \rangle}_{\rm E}$ (of the QHO) as a function of $N_{\tau}$ at fixed $m \omega^2 / \hbar = 1$ and $T/t_0 = 120$. The numerator is the MC estimator of the quantum expectation in the denominator, whose exact analytical result is given in \cref{eqn:x2}. The Metropolis MC estimates break down with increasing $N_{\tau}$, whereas ECMC is robust to increasing $N_\tau$ for this fixed choice of $n$. The error bars here show the standard error, as the larger MC error provides a less clear picture of the Metropolis deviation from $\overline{\langle x^2_j \rangle}_{\rm E}$ at large $N_{\tau}.$}
    \label{fig:x2}
\end{figure}

 This offers two routes to testing correctness. The first compares the MC sample mean
$\overline{\langle x^2_{j} \rangle}_{{\rm MC},n}$
against \cref{eqn:x2} for an array of $N_\tau$ values at fixed $T/t_0= 120$, where we define the timescale $t_0 = 1 /|\omega|$.  For our event-chain method, \cref{fig:x2} presents excellent agreement between these quantities across a broad array of $N_\tau$ values (the sample size $n = 8\times 10^4$ is fixed). This provides strong preliminary evidence for the correctness of our method. \cref{fig:x2}
also compares these two quantities for the same array of $N_\tau$ values using Metropolis MC with the same fixed sample size of $n = 8\times 10^4$. We again observe excellent agreement for the smaller values of $N_\tau$, but this is followed by a discrepancy at larger values of $N_\tau$. This discrepancy increases with $N_\tau$ and is a consequence of the large-$N_\tau$ breakdown of Metropolis MC in the context of path-integral quantum mechanics.  We discuss this breakdown and contrast it with the performance of our method in \cref{section:csd_atc}. 

\par
\begin{figure}
    \centering
\includegraphics[width=\linewidth]{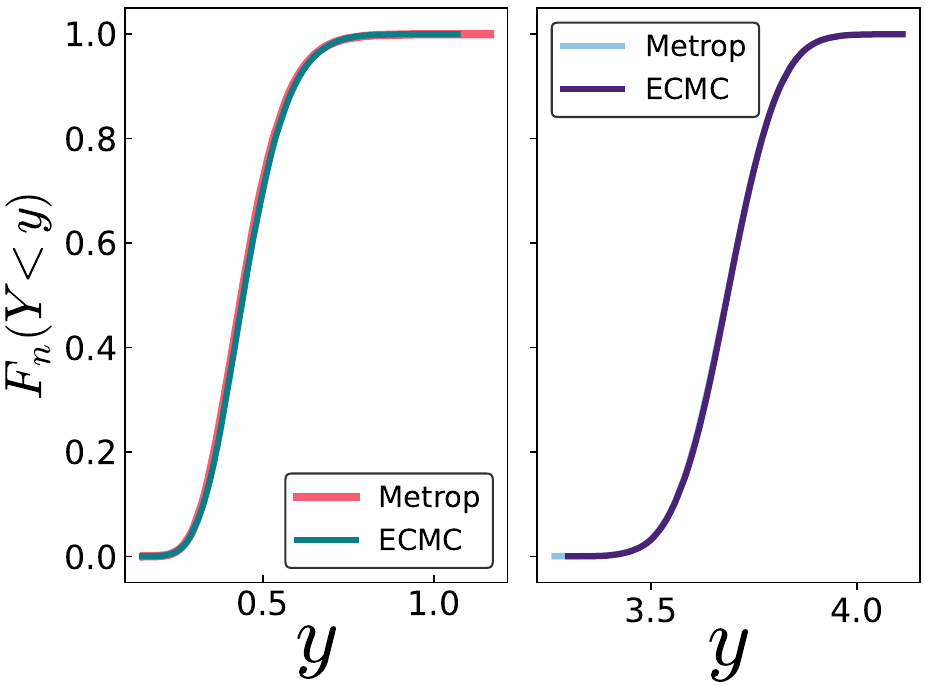}
    \caption{Empirical cumulative distribution functions (defined in \cref{eq:ECDF}) of the QHO and QAH for both Metropolis MC and ECMC with asymmetric lifting. $m\omega^2/\hbar = 1.0$ and $T/t_0 = N_\tau = 50$ for the QHO and $m\omega^2/\hbar = -15.0$, $T/t_0 = 3.33$ and $N_\tau = 50$ for the QAH. Close agreement provides strong evidence of the two techniques sampling from the same Boltzmann distribution $\pi(\mathbf{x})$ for this less challenging choice of $N_\tau$.}
    \label{fig:cdf_qho}
\end{figure}

 The second correctness test compares the empirical cumulative distribution functions (ECDFs) 
\begin{align}
    F_n(y) := \frac{1}{n} \sum_{i = 1}^n \mathbb{I} \left[ \overline{ x^2_{j} }(s_i) < y \right] 
    \label{eq:ECDF}
\end{align}
of single simulations (of each model) using each method -- and at a modest value of $N_\tau$ before the onset of poor Metropolis sampling. Here, $s_i$ is the Monte Carlo time at sample $i$ and the indicator function $\mathbb{I}(A)$ is one/zero at Monte Carlo time $s_i$ if the inequality $\overline{ x^2_{j} }(t_i) < y$ does/does not hold for some $y \ge 0$. The ECDF therefore measures the number of samples with $\overline{ x^2_{j} } < y \in [0, \infty)$, essentially smoothing out the roughness that is typically observed in a histogram. \cref{fig:cdf_qho} presents ECDFs of the QHO and QAH generated using both Metropolis MC and ECMC. For each model, the two ECDFs are in close agreement. This provides strong numerical evidence for both methods converging on the same probability distribution $\pi(\mathbf{x})$ for two key foundational models at this modest value of $N_\tau$.

\subsection{Thermalisation} \label{sec:therm}
Thermalisation is the process of equilibrating a Markov chain: the simulation must start in some given state but that state may not be fully representative of $\pi(\mathbf{x})$. We are free to choose any initial state, even one that is far from what would be expected at equilibrium; the system then evolves according to the Monte Carlo procedure, eventually reaching equilibrium. The samples taken during this thermalisation process must be discarded, as they do not represent the equilibrium distribution. 
\par
\begin{figure}
    \centering
    \includegraphics[width=\linewidth]{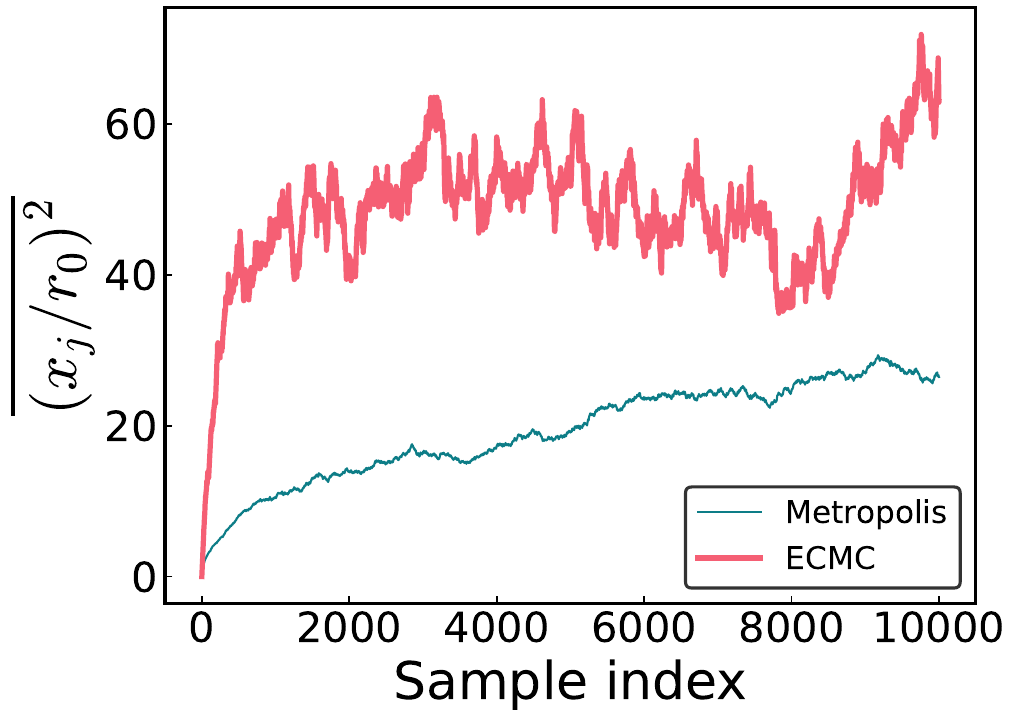}
    \caption{Metropolis MC (thin teal line) and ECMC (thick pink line) trace plots of $\overline{x^2_j}$ against sample index, for the QHO with $m \omega^2 / \hbar = 1.0$,  $T/t_0 = 120$ and $N_{\tau} = 12000$.  The ECMC simulation has thermalised within the presented timescale whereas the Metropolis MC simulation has not.}
    \label{fig:trace}
\end{figure}

 Before presenting the main results concerning performance at equilibrium in \cref{section:csd_atc}, we analyse the thermalisation process of the QHO for both Metropolis MC and ECMC, starting from two important initial configurations. This allows us to elucidate differences in algorithm dynamics. \cref{fig:trace} shows trace plots of $|{\bf x}|^2$ for both Metropolis MC and ECMC for $N_{\tau} = 12000$, $T/t_0 = 120$, when starting from ${\bf x} = 0$. Metropolis MC fails to thermalise within $10^4$ samples, whereas ECMC thermalises after around $1500$ samples. This reflects the superior efficiency of ECMC, which we explore in detail below.

\par We next present results for a far-from-equilibrium initial configuration defined by $x_j/r_0=1000$ for all $j \in \mathcal{T}$. Thermalisation from this configuration is more challenging than from ${\bf x} = 0$, and the equilibration time is strongly dependent on the choice of algorithm. We therefore show these results for a much smaller system ($N_{\tau}=8$) and the same strong coupling ($\delta \tau/t_0 = 0.01$) as in \cref{fig:trace}. This allows us to present a complete picture of the system and analyse performance with the kinetic action $S_K$ dominant, as is the case when Metropolis MC breaks down in the continuum-time limit. More precisely, the potential action $S_V$ (which goes as $\delta \tau$) is not strong enough to induce fast Metropolis equilibration from this far-from-equilibrium configuration, as the kinetic term favours all particle positions taking the same value.

\par
\begin{figure*}[t!]
    \centering
    \includegraphics[width=\textwidth]{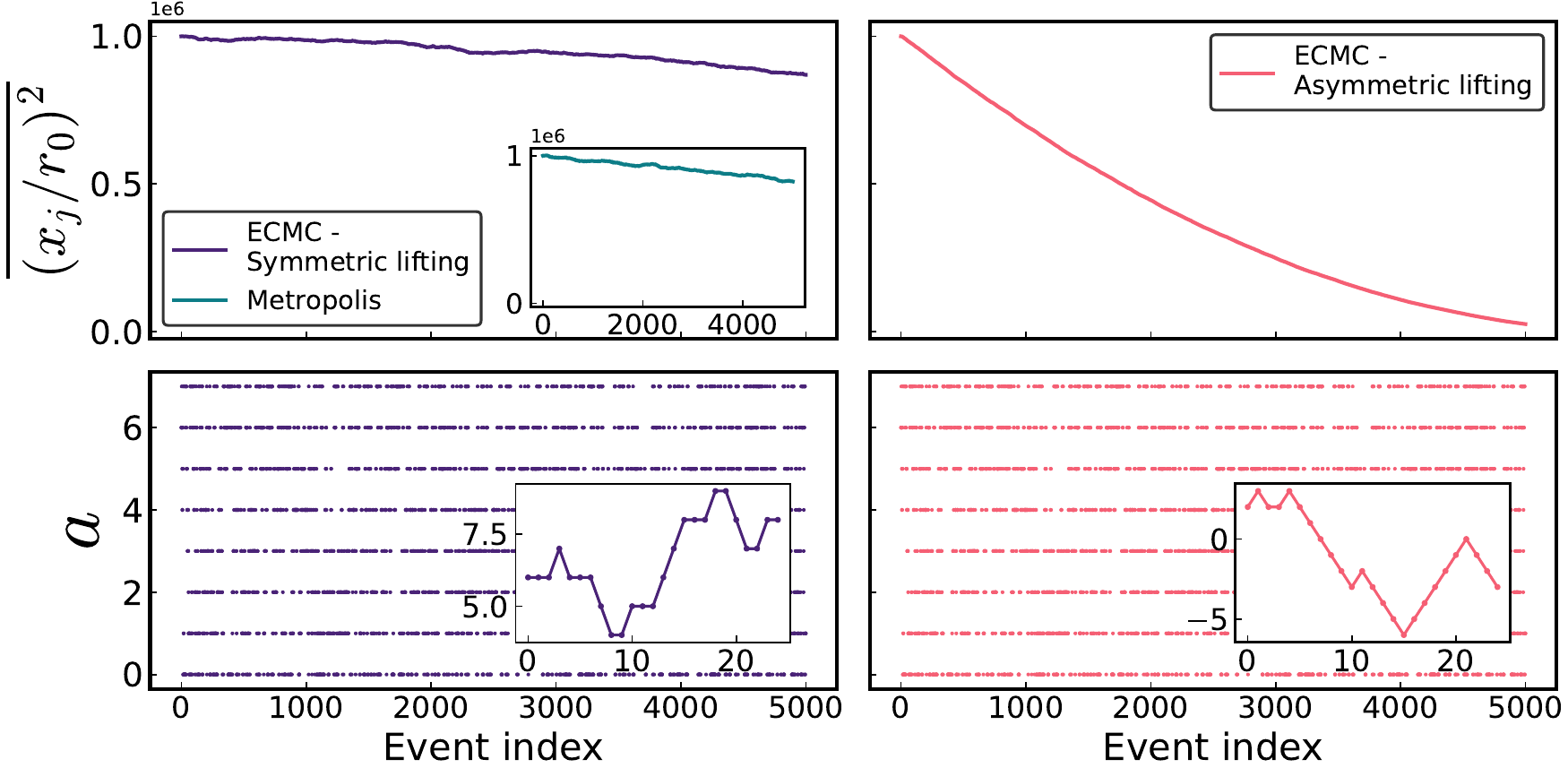}
    \caption{Thermalisation processes for ECMC with symmetric (left column) and asymmetric (right column) lifting schemes for the QHO with $m \omega^2 = 1.0$,  $T/t_0 = 0.08$, $N_{\tau} = 8$ and initial configuration $x_j / r_0 = 1000$ for all $j \in \mathcal{T}$.  Top row: $\overline{(x_j/r_0)^2}$ as a function of ECMC event index. The inset plot on the left panel shows this for the Metropolis algorithm. Bottom row: the active-particle index $a$ as a function of  ECMC event index. The insets in the bottom row show the active-particle index for the first 25 events, where the periodic boundary conditions on $\mathcal{T}$ have been unwrapped to better demonstrate the long excursions that asymmetric lifting generates on $\mathcal{T}$.}
    \label{fig:active_particle_thermalisation_symm}
\end{figure*}

 For ECMC with both the symmetric and asymmetric lifting schemes, \cref{fig:active_particle_thermalisation_symm} shows trace plots of both $\overline{(x_j/r_0)^2}$ and the index of the active particle, each as a function ECMC event index. In addition, the inset shows the trace plot of $\overline{(x_j/r_0)^2}$ as a function of sample index for Metropolis MC. The $\overline{(x_j/r_0)^2}$ trace plots demonstrate that ECMC with asymmetric lifting achieves much faster equilibration than both Metropolis MC and ECMC with symmetric lifting, with the latter two demonstrating similar equilibration performance. 

\par This improvement when using the asymmetric scheme occurs because the probability of a reversal of the direction of motion on the position space is small for the asymmetric lifting scheme in the limit of strong coupling, i.e. in the continuum-time limit. An active particle moving towards the minimum of the potential energy is therefore very likely to be followed by the next active particle also moving towards the minimum of the potential. In addition, it is likely that the next active particle will not be the previously active particle; i.e. that the active particle at event time $s_{k+1}$ is unlikely to be the same particle that was active at time $s_{k-1}$; as the currently active (at event time $s_k$) particle advances towards the previous active particle. In the symmetric lifting scheme, by contrast, the direction of motion on the position space flips with probability $1/2$, which induces sub-optimal random-walk behaviour and the slow thermalisation seen in \cref{fig:active_particle_thermalisation_symm}. This is reflected in the lower insets of \cref{fig:active_particle_thermalisation_symm}, which present the trace plots of the active-particle index $a$ over the first $25$ events (for each lifting scheme). For the asymmetric lifting scheme, we observe $a$ making extended excursions in a single direction through the space of active particles $\mathcal{T}$ (the time lattice), before reversing. For the symmetric lifting scheme, the dynamics of $a$ replicate a random walk on $\mathcal{T}$. For completeness, Metropolis MC cannot induce collective particle dynamics as the active particle moves around the time lattice $\mathcal{T}$ uniformly at random, i.e. with non-local moves.  The strong coupling then results in the slow thermalisation seen in the upper inset of \cref{fig:active_particle_thermalisation_symm}.

\subsection{Critical slowing down}\label{section:csd_atc}

The slow thermalisation process of Metropolis MC reflects the challenges that it faces at equilibrium in the continuum-time limit. The kinetic action couples neighbouring particles and becomes dominant in this limit, leading to strong particle correlations along the entire time lattice $\mathcal{T}$. This is characterised by the \emph{correlation length} $\xi_{\rm latt} \sim t_0 /\delta\tau$ for $\delta\tau / t_0 \ll 1$ in the case of the QHO (see Appendix~\ref{app:CorrelationLength}) and results in increasingly large clusters of particles with similar positional values, inducing asymptotically slow mixing under single-particle Metropolis dynamics. This phenomenon of asymptotically slow mixing due to a divergent correlation length is called \emph{critical slowing down}. 

\par
\begin{figure}
    \includegraphics[width=\linewidth]{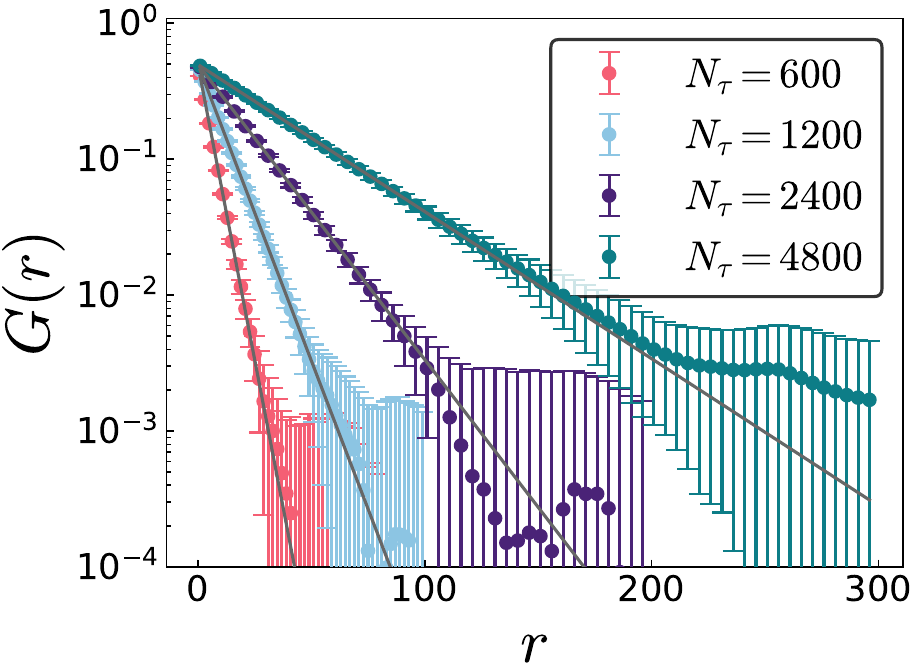}
    \caption{Lattice correlation function (defined in \cref{eqn:corr_func}) against site separation $r$ around the time lattice $\mathcal{T}$.  Estimates are presented for the QHO with $T/t_0= 120$, $m\omega^2/\hbar = 1.0$ and $N_{\tau} = 600, 1200, 2400, 4800$ (from left to right in the figure).  The correlations decay with increasing $r$ at each fixed $N_\tau$.  The lattice correlation length (defined in Appendix~\ref{app:CorrelationLength}) increases with increasing $N_\tau$, from $5.0$ at $N_{\tau} = 600$ to $40.1$ at $N_{\tau} = 4800$, reflecting the divergent lattice correlation length and onset of critical slowing down in the large-$N_\tau$ limit.}
    \label{fig:corr}
\end{figure}

 To visualise the correlation length, \cref{fig:corr} presents ECMC estimates of the \emph{lattice correlation function} 
\begin{equation}\label{eqn:corr_func}
\begin{split}
  G(r) = \frac{1}{N_{\tau}}\sum_j \langle x_j x_{j + r} \rangle_{\rm E} 
\end{split}
\end{equation}
as a function of separation $r$ along $\mathcal{T}$, for the QHO with $N_{\tau} = 600, 1200, 2400$ and $4800$ at fixed $T/t_0 = 120$. The correlations decay more slowly with $r$ as the value of $N_\tau$ increases. This reflects the  correlation length diverging in the continuum-time limit and necessitates well-designed sampling dynamics to generate efficient collective motion of neighbouring particles, in analogy with the cluster algorithms developed for the 2D Ising model~\cite{Swendsen1987Nonuniversal,Wolff1989Collective}. In this subsection, we demonstrate numerically that ECMC achieves this with optimal exploration of $\mathcal{T}$ when implemented with the asymmetric lifting scheme.

\par
\begin{figure}
    \centering
    \includegraphics[width=\linewidth]{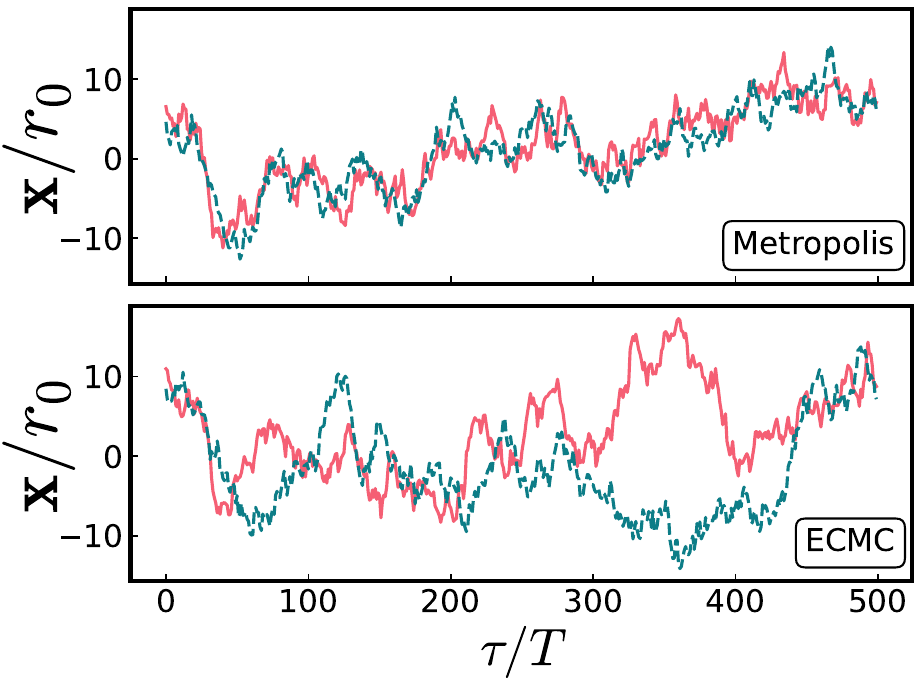}
    \caption{Two Metropolis (top) and ECMC (bottom) trajectories (i.e. $\mathbf{x}$ plotted against $\tau$ at two different sampling events) for $N_{\tau}=500$, $\delta \tau /t_0 = 0.01$ and $m\omega^2/\hbar = 1.0$. The second trajectory (dashed teal line) is the sample taken 500 sampling events later than the first (solid pink line).}
    \label{fig:trajectories}
\end{figure}

 The slow dynamics caused by the strong spatial correlations are characterised by the autocorrelation of the Markov chain, i.e. the correlation between trajectories generated by the Markov chain.  This arises by construction in MCMC, but is significantly worse when an algorithm is affected by critical slowing down. In such cases, the decorrelation timescale (\cref{eqn:decorr}) diverges in the large-$N_\tau$ limit, and can become prohibitively large at modest values of $N_\tau$. This is reflected in \cref{fig:trajectories}, which shows two generated trajectories each for Metropolis (top) and ECMC (bottom) for the QHO with $N_{\tau}=500$, $\delta \tau /t_0= 0.01$. The trajectories represented by the dashed teal lines are 500 samples later than the ones shown in solid pink. The trajectories generated by the Metropolis simulation differ only very slightly after 500 sampling events (i.e. after 500 Metropolis sweeps). By contrast, those generated by ECMC with asymmetric lifting differ significantly after 500 sampling events.

\par The decorrelation timescale is characterised via the autocorrelation function 
\begin{equation} \label{eqn:decorr}
    C_A(s) = \lim_{n \to \infty} \frac{1}{n} \sum_{s' = 0}^n \left(A_{s'} - \langle A \rangle_{{\rm MC},n} \right) \left(A_{s' + s} - \langle A \rangle_{{\rm MC},n} \right) 
\end{equation}
of some observable observable $A(\mathbf{x})$. Here, $A_s$ denotes the value of $A$ at Monte Carlo time $s$. The corresponding integrated autocorrelation time (IACT) is then defined as 
\begin{equation} \label{eqn:iact}
    s_{\rm int} = \Delta s \left( 1 + 2 \sum_{s=1}^{\infty} \frac{C_A(s)}{C_A(0)} \right) ,
\end{equation}
and we identify this with the decorrelation timescale if $A$ is the slowest macroscopic observable in the system.  Here we set $A = \overline{\bf x} := \sum_i x_i / N$ (i.e. the configurational mean of the positions) which we assume to be the slowest observable.

\par Intuitively, $s_{int}$ describes the length of Monte Carlo time that must typically pass before the process `forgets’ its current state ($C_A(s) \sim \exp (-s/s_{\rm int})$ for an exponentially decaying $C_A(s)$).  To translate this to the number of CPU operations required to generate independent samples, we must also consider the number of CPU operations per unit of MC time.  This is constant for Metropolis MC but proportional to the mean event rate $\Lambda$ for ECMC.  We therefore define the computational effort $\Omega$ for generating independent samples as 
\begin{align}
    \Omega := \begin{cases}
        f_0 \, s_{\rm int} & \text{for Metropolis MC}, \\
        \Lambda \, s_{\rm int} & \text{for ECMC} .
    \end{cases}
\end{align}
Here, $f_0$ is some fixed rate (with a numerical value of one in our units) and $\Lambda \sim N_\tau^{1/2}$ (see Appendix~\ref{app:MeanEventRate}).

\begin{figure*}[t!]
    \centering
\includegraphics[width=0.9\linewidth]{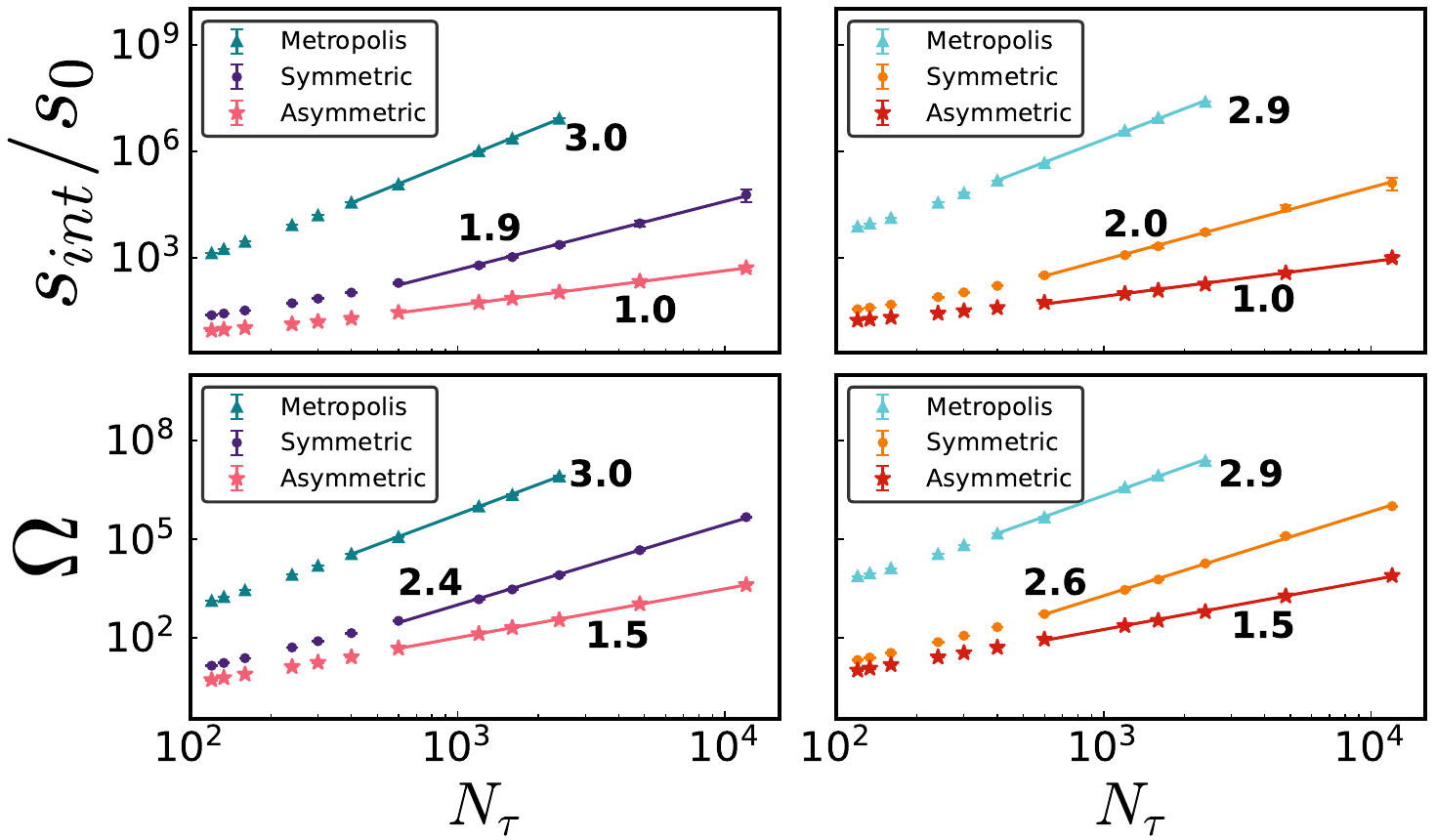}
    \caption{IACT ($s_{int}$) and computational effort ($\Omega$) as functions of $N_{\tau}$ for the QHO (left column) and QAH (right column). $T /t_0 = 120$ and $m = \omega^2 = 1.0$ for the QHO, and $m = 1.0$, $\omega^2 = -5.0$ for the QAH, for Metropolis MC (triangles) and ECMC with symmetric (circles) and asymmetric (stars) lifting schemes. The top row shows $s_{int}$ and the bottom row shows $\Omega$, the left column shows the QHO and the right one the QAH. Fits to $N_\tau^\gamma$ are made to the large-$N_{\tau}$ regions of each plot, with each $\gamma$ estimate shown in bold text next to the corresponding line. The error of each $\gamma$ estimate is 0.0 to two significant figures.
    }
    \label{fig:iact}
\end{figure*}

\par \cref{fig:iact} presents estimates of both $s_{\rm int}$ and $\Omega$ against $N_{\tau}$ (at fixed total Euclidean time $T/t_0 = 120$) for Metropolis MC and ECMC simulations of the QHO and QAH (we define the fundamental MC timescale $s_0$ as the total elapsed MC time between adjacent samples).  At large $N_\tau$, the results are consistent with $s_{\rm int} \sim N_{\tau}^3$ for Metropolis MC, $s_{\rm int} \sim N_{\tau}^{2}$ for ECMC with symmetric lifting and $s_{\rm int} \sim N_{\tau}$ for ECMC with asymmetric lifting.  This translates to an $\Omega \sim N_{\tau}^3$ for Metropolis MC, $\Omega \sim N_{\tau}^{5/2}$ for symmetric ECMC and $s_{\rm int} \sim N_{\tau}^{3/2}$ for asymmetric ECMC. The poor $s_{\rm int}$ scaling of the Metropolis algorithm reflects its poor sampling performance in the large-$N_\tau$ limit, i.e. its failure to generate independent samples on reasonable computational timescales, resulting in the poor estimates of $\overline{ \langle x^2_{j} \rangle}_{{\rm MC},n} / \overline{ \langle x^2_{j} \rangle}_{\rm E}$ at the larger values of $N_\tau$ shown in \cref{fig:x2}. In contrast, the $s_{\rm int}$ scaling of each ECMC variant is significantly more favourable, reflecting much faster generation of independent samples. In particular, the asymmetric scheme achieves $s_{\rm int} \sim N_\tau$ by conserving velocity at kinetic events.  Since $\overline{\bf x}$ has speed $\widetilde{v}_0 / N$ and the kinetic action becomes dominant with increasing $N_\tau$, this results in $\overline{\bf x}$ crossing its width ballistically in $\mathcal{O}(N_\tau)$ units of MC time in the large-$N_\tau$ limit (we show in Appendix~\ref{app:VarXbar} that ${\rm Var}(\overline{\bf x}) = \hbar / (m\omega^2 T) = \mathcal{O}(1)$). 

\par We observe that the computational effort of the asymmetric scheme aligns with the $\mathcal{O}(N^{3/2})$ computational effort of optimally configured ECMC for one-dimensional translationally symmetric models of $N$ pairwise interacting particles in statistical physics~\cite{Lei2019ECMCwithFactorFields,gulliford_optimal_2026}, but that this is through an $\mathcal{O}(1)$ mean event rate and an $\mathcal{O}(N^{3/2})$ IACT in the statistical-physics case (in which the analogue of the kinetic action does not strengthen with increasing $N$). This optimal scaling is reflected in the thermalisation plots of \cref{fig:active_particle_thermalisation_symm}. The asymmetric lifting scheme encourages long excursions of the active-particle index along the time lattice $\mathcal{T}$. In contrast, while it still achieves superior equilibrium mixing than that of Metropolis MC, the symmetric scheme exhibits random-walk behaviour on $\mathcal{T}$ during thermalisation. This motivates its poorer performance, relative to the asymmetric scheme, at equilibrium.

\par The performance gains of ECMC over Metropolis MC are also robust to the double-well structure of the QAH. \cref{fig:iact} additionally presents estimates of both $s_{\rm int}$ and $\Omega$ against $N_{\tau}$ for Metropolis MC and ECMC simulations of the QAH. Metropolis MC is again consistent with $s_{\rm int} \sim N_{\tau}^{3}$ and $\Omega \sim N_{\tau}^{3}$, while ECMC is consistent with $s_{\rm int} \sim N_{\tau}^{2}$ and $\Omega \sim N_{\tau}^{5/2}$ for symmetric lifting, and $s_{\rm int} \sim N_{\tau}$ and $\Omega \sim N_{\tau}^{3/2}$ for asymmetric lifting. As the value of $|\omega^2/\tilde{\lambda}|$ increases, it becomes more difficult for particles to transition between the wells of the anharmonic potential; here each $s_{\rm int}$ is measured against a value of $|\omega^2/\tilde{\lambda}|$ at which transitions occur on shorter MC timescales than the total simulation time. We discuss below the possibility of exploiting the fundamental properties of ECMC to deal with larger values of $|\omega^2/\tilde{\lambda}|$.

\section{Discussion}\label{section:discussion}
Previous approaches to Monte Carlo sampling for path-integral quantum mechanics were based on reversible Markov chains. These were foundational in developing the concept, but efficient sampling becomes increasingly challenging in the approach to the continuum-time limit. This is because the kinetic action dominates in this limit, which induces a divergent correlation length that makes it increasingly difficult to generate independent trajectories. This is characterised by the HMC and Metropolis algorithms requiring, respectively, $\mathcal{O}(N_{\tau}^{9/4})$ and $\mathcal{O}(N_{\tau}^3)$ CPU operations to generate independent samples. Our approach, by contrast, is based on a non-reversible Markov process. When combined with factorisation and asymmetric lifting, it induces collective particle dynamics that relax local density variations on fast timescales. This leads to the requirement of only $\mathcal{O}(N_{\tau}^{3/2})$ CPU operations to generate independent samples in the one-dimensional quantum harmonic and anharmonic oscillators.

\par The dynamics of the active particle on the time lattice $\mathcal{T}$ contribute significantly to the sampling efficiency of ECMC. In contrast to the uniformly random selection of the active particle in the Metropolis case, the asymmetric lifting scheme that we have developed for ECMC rapidly explores the position space $\mathcal{S}$ by compounding motion through it. When starting far from equilibrium with $|x_i / r_0| \gg 1$ for all particles $i$ and the active particle moving towards $x_a = 0$, a reversal of motion on either $\mathcal{S}$ or $\mathcal{T}$ becomes less likely with increasing $N_\tau$. This means that when one particle moves a long distance on $\mathcal{S}$, neighbouring ones become more likely to do so.  This is achieved through local moves on $\mathcal{T}$ with long excursions in a fixed direction, leading to rapid relaxation to equilibrium -- and reflected in efficient generation of independent trajectories at equilibrium.

\par The symmetric lifting scheme has a nonzero probability of the active particle remaining active and reversing its direction of motion on $\mathcal{S}$ following a kinetic event, making the long excursions on $\mathcal{T}$ (when starting from the far-from-equilibrium configuration) less likely than in the asymmetric case.
CPU time is effectively wasted moving the same active particle backwards and forwards on $\mathcal{S}$. This results in more diffusive position-space dynamics, but even the symmetric lifting scheme provides an $\mathcal{O}(N_{\tau}^{1/2})$ improvement on the Metropolis equilibrium sampling efficiency for both the QHO and QAH models. This implies that the sampling improvements presented in the case of the asymmetric lifting scheme are a result of the dynamics on both $\mathcal{S}$ and $\mathcal{T}$. 

\par As a result of its improved scaling compared to HMC, extensions of our method into quantum chemistry could offer an alternative route to the ring-polymer approach to path-integral molecular dynamics, thereby avoiding use of the FFT. In addition, the ECMC-specific concepts of factorisation and subsampling could then efficiently resolve long-range interactions~\cite{Kapfer2016Cell-vetoMCAlgorithm,Faulkner2018AllAtomComputations}.

\par More consequentially, previous worldline Monte Carlo simulations of the critical coupling in Yukawa theory were limited by the undersampling problem \cite{edwards_applications_2019}, and critical slowing down would similarly limit Metropolis MC simulations. Our method, on the other hand, is well-suited to accurate high-efficiency simulations without encountering such problems.  This would require the computation of the total energy of each sampled worldline trajectory, but the overall task should require asymptotically less computational effort with our ECMC method than the Metropolis and HMC approaches, due to its asymptotically lower computational effort when sampling on $\mathcal{S}$.

\par We leave the extension of our method to the worldline formalism of QFT as a topic of future work. This will involve augmenting the state space to include the total propagation time $T$ and then extending the Monte Carlo sampling procedure to explore the resultant joint space. This would allow us to apply our method to challenging relativistic problems such as bound-state formation mediated by trajectories exchanging gauge bosons and the Casimir effect.  Each case can encounter large-distance (infrared) divergences, making standard numerical integration over $T$ a challenge -- but Monte Carlo sampling on the joint space could prove a powerful alternative.  In addition, the former example involves multi-particle trajectories with interactions that become singular whenever pairs of trajectories approach, while the latter requires computation of the intersection of trajectories with surfaces defining conducting plates.  ECMC is a continuous-time Markov process and therefore well-suited to dealing with both challenges: singularities can be continuously approached, and it is possible to calculate the precise MC time at which the active-particle position intersects with a surface. Moreover, the important physics of these models takes place in compact regions of the state space which allows for the use of the highly efficient factor-field framework of ECMC~\cite{lei_event-chain_2019}.
It will also be interesting to exploit the non-reversible continuous-time ECMC dynamics to incorporate teleportation portals~\cite{Bierkens2023PDMPsWithBoundaries} and non-reversible tempering with respect $\hbar$ to deal more efficiently with quantum-mechanical tunnelling.

\par In conclusion, we have demonstrated  $\mathcal{O}(N_\tau^{3/2})$ and $\mathcal{O}(N_\tau^{3/4})$ improvements in sampling efficiency compared with the Metropolis and HMC approaches to path integral sampling, for both the quantum harmonic and anharmonic oscillators. 
We have shown that ECMC with asymmetric lifting achieves this by alleviating the sampling challenges that arise due to the onset of strong correlations in the approach to the continuum-time limit -- through a combination of deterministic dynamics on the state space $\mathcal{S}$ and well-designed dynamics on the time lattice $\mathcal{T}$. We argue that this method demonstrates significant potential for extensions to worldline QFT, with significant promise for models on compact state spaces. 

\FloatBarrier

\begin{acknowledgments}
We are grateful to D.~A. Steck for helpful discussions and to I. Ahumada for sharing his insight on worldline numerics.  M.~F.~F. is supported by EPSRC grant UKRI4536.  For the purpose of open access, we have applied a Creative Commons Attribution (CC BY) licence to any Author Accepted Manuscript version arising from this submission.  Simulations were performed using the Scientific Computing Research Technology Platform at the University of Warwick.
\end{acknowledgments}

\FloatBarrier
\appendix 
\crefalias{section}{appendix}
\onecolumngrid

\section{Code and simulation data}

Code is freely available on GitHub at \href{https://github.com/michaelfaulkner/super-aLby}{https://github.com/michaelfaulkner/super-aLby}, commit hash \href{https://github.com/michaelfaulkner/super-aLby/commit/de5338e62a421c9847cdccd8c7615a439a1f7087}{de5338e}. All simulation results can be reproduced by following instructions in the README. All simulation data is available on Zenodo at \href{https://doi.org/10.5281/zenodo.25298273}{https://doi.org/10.5281/zenodo.25298273}~\cite{kane_2026_25302967}. During thermalisation, all Metropolis simulations modified the variance $\sigma^2$ of the noise distribution to target an acceptance rate of 0.44.  Simulations for Figs~\ref{fig:x2}--\ref{fig:trace} and \ref{fig:corr}--\ref{fig:iact} started from ordered configurations.  The trace plots in Fig.~\ref{fig:active_particle_thermalisation_symm} started far from equilibrium with $x_j / r_0 = 1000$ for all $j \in \mathcal{T}$ and were reconstructed from a skeleton formed at events.  To bypass memory constraints when simulating large numbers of particles, all other samples were formed by recording the corresponding configurational value with some $\mathcal{O}(N_\tau)$ frequency for Metropolis MC (with MC time rescaled accordingly for \cref{fig:iact}) and some $\mathcal{O}(1)$ frequency for ECMC (follow the README for exact details).  Results in Figs~\ref{fig:x2}, \ref{fig:corr} and \ref{fig:iact} were each averaged across 10 independent simulations. Each of these simulations consisted of $\sim 10^4$ samples for Figs~\ref{fig:x2} and \ref{fig:corr}, and a number of samples that grows with $N_\tau$ for \cref{fig:iact} (follow the README for exact details).  Errors in Figs~\ref{fig:x2} and \ref{fig:iact} were estimated using standard error estimates across the independent simulations.  Errors in Fig.~\ref{fig:corr} were estimated using the MC error. All non-visible error bars smaller than the marker size.

\section{Path-integral formalism}
\label{app:PathIntegralQM}

For an arbitrary scalar quantum particle evolving from initial position state $\ket{x_{\rm i}}$ at time $t = t_{\rm i}$ to final position state $\ket{x_{\rm f}}$ at time $t = t_{\rm f}$, the quantum mechanical propagator is defined as 
\begin{align} 
    K \left( x_{\rm f}, x_{\rm i}, t_{\rm f} - t_{\rm i} \right) := \bra{x_{\rm f}}e^{-i\hat{H} (t_{\rm f} - t_{\rm i})/\hbar}\ket{x_{\rm i}} 
\end{align} 
in operator notation and for a stationary Hamiltonian $\hat{H}$. Here, $\hat{H}$ is the Hamiltonian operator and $\hbar$ is the Planck constant (n.b. we assume one-dimensional position space). This propagator satisfies the position-space Schrödinger equation and gives the identity operator at $t_{\rm f} - t_{\rm i} = 0$. The first step towards the path-integral formalism then discretises time into $N_{\tau}$ intervals of length $\delta t$ to transform to the time-discretised propagator 
\begin{align} 
    \widetilde{K} ( x_{\rm f}, x_{\rm i}, N_\tau, \delta t ) = A \int \delta(x_0 - x_{\rm i})\mathbb{I}(x_{N_\tau} = x_{\rm f}) \exp \left( \frac{i}{\hbar} \sum_{j \in \mathcal{T}} \left[ \frac{m}{2\delta t} (x_{j + 1} - x_j)^2 - V(x_j)\delta t \right] \right) d\mathbf{x} ,
\end{align}
where the Dirac measure $\delta(\cdot)$ and indicator function $\mathbb{I}(\cdot)$ enforce the constraints $x_0 = x_{\rm i}$ and $x_{N_\tau} = x_{\rm f}$, respectively. In addition, $A > 0$ is some normalisation constant and we note that $\widetilde{K} \left( x_{\rm f}, x_{\rm i}, N_\tau, \delta t \right)$  turns into \cref{eq:ContPropagator} as $\delta t \to 0$ while $N_\tau \delta t$ remains constant (i.e. in the continuum-time limit).

\par The exponential in the propagator is complex valued and cannot therefore be interpreted as a probability distribution. We therefore transform to the time-discretised Euclidean propagator 
\begin{align} 
    \widetilde{K}_{\rm E} ( x_{\rm f}, x_{\rm i}, N_\tau, \delta\tau ) = A \int \delta(x_0 - x_{\rm i})\mathbb{I}(x_{N_\tau} = x_{\rm f}) \exp \left( -\frac{1}{\hbar} \sum_{j \in \mathcal{T}} \left[\frac{m}{2\delta\tau} (x_{j + 1} - x_j)^2 + V(x_j)\delta\tau \right] \right)  d\mathbf{x} 
\end{align}
by performing a Wick rotation to Euclidean time $\tau := it$ with $\delta\tau := i\delta t$. To express this in terms of an integral over closed trajectories, we now let 
\begin{align}
    x(\tau) = x_{\rm i} + (x_{\rm f} - x_{\rm i})\frac{\tau - it_{\rm i}}{T} + q(\tau) ,
\end{align}
where the function $q(\tau)$ satisfies $q(\tau = it_{\rm i}) = 0 = q(\tau = it_{\rm f})$ and $T = N_\tau \delta\tau$ is the total Euclidean time. This then leads to 
\begin{align} 
    \widetilde{K}_{\rm E} \left( N_\tau, \delta\tau, L, x_{\rm i} \right) =  \tilde{A} e^{-mL^2 / (2\hbar T)} \int \delta(q_0) \exp \left( -\frac{1}{\hbar} \sum_{j \in \mathcal{T}} \left[\frac{m}{2\delta\tau} (q_{j + 1} - q_j)^2 + 
    V(x_j)\delta\tau \right] \right) d\mathbf{q} ,
\end{align}
where $q_j := q(\tau = \tau_j)$ for all $j \in \{ 0, \dots, N_\tau - 1 \}$, $L = x_{\rm f} - x_{\rm i}$ is the vector from the $x_{\rm i}$ to $x_{\rm f}$, $\tilde{A} > 0$ is a normalisation constant, $\mathbf{q} = (q_0, \dots , q_{N_\tau - 1})$ and we have identified $q_{N_\tau} \equiv q_0$.

\par We are now able to express quantum expectations within this framework.  For our system, the expected value of some observable $f(x(t))$ measured at time $t = t'$ is defined as 
\begin{align} 
    \langle f(x(t=t')) \rangle_{x_{\rm f}, x_{\rm i}} :=  \frac{\bra{x_{\rm f}}e^{-i\hat{H} (t_{\rm f} - t')/\hbar} f(x(t')) e^{-i\hat{H} (t' - t_{\rm i})/\hbar} \ket{x_{\rm i}}}{\bra{x_{\rm f}}e^{-i\hat{H} (t_{\rm f} - t_{\rm i})/\hbar} \ket{x_{\rm i}}} ,
\end{align}
which generalises to observables measured at multiple times along the trajectory.  By applying analogous manipulations to the numerator, its time-discretised Euclidean analogue for quantum trajectories parametrised by $m, N_\tau, \delta\tau, L, x_{\rm i}$ is therefore 
\begin{align} 
    \langle f(x_j) \rangle_{{\rm E}, x_{\rm f}, x_{\rm i}} = 
    \frac{\int \delta(q_0) f(x_{\rm i} + jL/N_\tau + q_j) \exp \left( -\sum_{j \in \mathcal{T}} \left[m(q_{j + 1} - q_j)^2 / (2\delta\tau) + V(x_j)\delta\tau \right] / \hbar \right) d\mathbf{q}}{\int \delta(q_0) \exp \left( -\sum_{j \in \mathcal{T}} \left[m(q_{j + 1} - q_j)^2 / (2\delta\tau) + V(x_j)\delta\tau \right] / \hbar \right) d\mathbf{q}}  \label{eq:EuclideanExpectationDirichletBoundaries}
\end{align}
for any $j \in \{0, \dots, N_\tau - 1 \}$.  In this paper, we restrict to models with $x_{\rm i} = x_{\rm f}$ and integrate over all possible $x_{\rm i} = x_{\rm f}$ (i.e. periodic boundaries).  \cref{eq:EuclideanExpectationDirichletBoundaries} then becomes the time-discretised Euclidean analogue of the quantum expectation of $f(x_j)$ given in \cref{eq:EuclideanExpectation}:
\begin{align} 
    \langle f(x_j) \rangle_{\rm E}
    = \int f(x_j) \pi(\mathbf{x}) d\mathbf{x} , 
\end{align}
where
\begin{align} 
    \pi(\mathbf{x}) \propto \exp \left( -\frac{1}{\hbar} \sum_{j \in \mathcal{T}} \left[\frac{m}{2\delta\tau} (x_{j + 1} - x_j)^2 + V(x_j)\delta\tau \right] \right) 
\end{align}
is the Boltzmann probability distribution over closed, translationally symmetric trajectories with propagation time $T = N_\tau \delta\tau$. It is straightforward to transform to sampling with respect to \cref{eq:EuclideanExpectationDirichletBoundaries} by adapting management of the potential and boundary particle.

\section{Event-chain Monte Carlo}

This appendix presents some important ECMC results: i) an informal argument that each of the three ECMC variants are stationary Markov processes, ii) the scaling (with $N_\tau$) of the mean event rate of factorised ECMC, and iii) the scaling (with $N_\tau$) of the IACT of factorised ECMC with asymmetric lifting in the QHO.

\subsection{Stationarity}
\label{app:ECMCstationarity}

Let $\mathbf{v} = (v_0, \dots, v_{N_\tau - 1})^{\mathsf T}$ be the
$N_\tau$-particle velocity vector, where each component $v_i \in \{ 0, \pm \widetilde{v}_0 \}$ with $\widetilde{v}_0 > 0$ the fixed speed.  Let $\mathbf{v}$ be uniformly distributed amongst its $N_\tau$ components such that 
\begin{equation}
  v_i = 0 \;\; \forall\, i \neq a
  \qquad \text{and} \qquad
  v_a = \pm \widetilde{v}_0 
\end{equation}
at any given MC time.  The velocity distribution $\mu(\mathbf{v})$ is therefore the uniform distribution over the set of all such velocity vectors $\widetilde{\mathcal{V}}$, i.e. $\mu(\mathbf{v}) = 1 / (2N_\tau)$ as the set contains $|\widetilde{\mathcal{V}}| = 2N_\tau$ elements.  We then define the joint distribution 
\begin{equation}
  p(\mathbf{x}, \mathbf{v}) = \pi(\mathbf{x})\,\mu(\mathbf{v}) = \frac{1}{2N_\tau}\,\pi(\mathbf{x})
\end{equation}
over $\mathbf{x}$ and $\mathbf{v}$.  We use the notation $[\cdot]^+ = \max(0, \cdot)$ and denote the augmented state as $(\mathbf{x}, \mathbf{v})$ throughout this appendix.

Now let
\begin{equation}
  \mathbf{v}_a = (0, \dots, 0, v_a, 0, \dots, 0)^{\mathsf T} 
\end{equation}
and compute the joint probability density associated with being in augmented state $(\mathbf{x}, \mathbf{v}_a)$ at MC time $s + \Delta s$:
\begin{equation}
  p(\mathbf{x}, \mathbf{v}_a, s + \Delta s)
  = p(\mathbf{x} - \mathbf{v}_a \Delta s, \mathbf{v}_a, s)
  \underbrace{\Big( 1 - \sum_{\mathbf{v} \neq \mathbf{v}_a} \lambda_{\mathbf{v}_a,\mathbf{v}}(\mathbf{x} - \mathbf{v}_a \Delta s)\,\Delta s \Big)}_{
    \substack{\text{probability density associated with}  \\ \text{advancing into } (\mathbf{x}, \mathbf{v}_a)
    \text{ from } (\mathbf{x} - \mathbf{v}_a \Delta s,\, \mathbf{v}_a)}}
  + \sum_{\mathbf{v} \neq \mathbf{v}_a} p(\mathbf{x}, \mathbf{v}, s)\,\lambda_{\mathbf{v},\mathbf{v}_a}(\mathbf{x})\,\Delta s + \mathcal{O}(\Delta s^2),
\end{equation}
where $\lambda_{\mathbf{v},\mathbf{v}'}(\mathbf{x})$ is the rate of transitioning from $\mathbf{v}$ to $\mathbf{v}'$ at position $\mathbf{x}$.  We now Taylor expand around the augmented state $(\mathbf{x}, \mathbf{v}_a)$:
\begin{align}
  p(\mathbf{x}, \mathbf{v}_a, s + \Delta s)
  = {} & \Big[ p(\mathbf{x}, \mathbf{v}_a, s) - \mathbf{v}_a \cdot \nabla p(\mathbf{x}, \mathbf{v}_a, s)\,\Delta s
         + \mathcal{O}(\Delta s^2) \Big]
         \Big( 1 - \sum_{\mathbf{v} \neq \mathbf{v}_a} \left(\lambda_{\mathbf{v}_a,\mathbf{v}}(\mathbf{x}) + \mathcal{O}(\Delta s)\right)\,\Delta s \Big) \nonumber \\
       & + \sum_{\mathbf{v} \neq \mathbf{v}_a} p(\mathbf{x}, \mathbf{v}, s)\,\lambda_{\mathbf{v},\mathbf{v}_a}(\mathbf{x})\,\Delta s  + \mathcal{O}(\Delta s^2) ,
\end{align}
so that
\begin{align}
  \frac{p(\mathbf{x}, \mathbf{v}_a, s + \Delta s) - p(\mathbf{x}, \mathbf{v}_a, s)}{\Delta s}
  = {} & - \mathbf{v}_a \cdot \nabla p(\mathbf{x}, \mathbf{v}_a, s) - p(\mathbf{x}, \mathbf{v}_a, s) \sum_{\mathbf{v} \neq \mathbf{v}_a} \lambda_{\mathbf{v}_a,\mathbf{v}}(\mathbf{x}) \nonumber \\
       & + \sum_{\mathbf{v} \neq \mathbf{v}_a} p(\mathbf{x}, \mathbf{v}, s)\,\lambda_{\mathbf{v},\mathbf{v}_a}(\mathbf{x}) + \mathcal{O}(\Delta s)
\end{align}
\begin{equation}
  \Longrightarrow
  \partial_t p(\mathbf{x}, \mathbf{v}_a, s) = \sum_{\mathbf{v} \neq \mathbf{v}_a} \Big[ p(\mathbf{x}, \mathbf{v}, t)\,\lambda_{\mathbf{v},\mathbf{v}_a}(\mathbf{x}) - p(\mathbf{x}, \mathbf{v}_a, s) \,\lambda_{\mathbf{v}_a,\mathbf{v}}(\mathbf{x}) \Big]
    - \mathbf{v}_a \cdot \nabla p(\mathbf{x}, \mathbf{v}_a, s).
\end{equation}
Stationarity then requires that $\partial_t p = 0$ 
\begin{equation}
  \Longrightarrow
  \mathbf{v}_a \cdot \nabla p(\mathbf{x}, \mathbf{v}_a, s)
  = \sum_{\mathbf{v} \neq \mathbf{v}_a} \Big[ p(\mathbf{x}, \mathbf{v}, s)\,\lambda_{\mathbf{v},\mathbf{v}_a}(\mathbf{x}) - p(\mathbf{x}, \mathbf{v}_a, s) \,\lambda_{\mathbf{v}_a,\mathbf{v}}(\mathbf{x}) \Big].
\end{equation}

Now $p(\mathbf{x}, \mathbf{v}, s) \propto \exp(- S_E(\mathbf{x}) / \hbar)$ for all $(\mathbf{x}, \mathbf{v})$
\begin{equation}
  \Longrightarrow\frac{\mathbf{v}_a \cdot \nabla p(\mathbf{x}, \mathbf{v}_a, s)}{p(\mathbf{x}, \mathbf{v}_a, s)}
  = -\frac{1}{\hbar} \, \mathbf{v}_a \cdot \nabla S_E(\mathbf{x})
\end{equation}
\begin{equation}
  \Longrightarrow
  \;
  \frac{1}{\hbar}\, \mathbf{v}_a \cdot \nabla S_E(\mathbf{x})
  = \sum_{\mathbf{v} \neq \mathbf{v}_a} \Big[ \lambda_{\mathbf{v}_a,\mathbf{v}}(\mathbf{x}) - \lambda_{\mathbf{v},\mathbf{v}_a}(\mathbf{x}) \Big],
  \;
  \label{eq:stationarity}
\end{equation}
since $p(\mathbf{x}, \mathbf{v}, t)$ is uniform in $\mathbf{v}$.  One solution to the stationarity condition in Eq.~\eqref{eq:stationarity} is 
\begin{equation}
    \lambda_{\mathbf{v},\mathbf{v}'}(\mathbf{x})
  = \underbrace{\frac{1}{\hbar}\left[\, \mathbf{v} \cdot \nabla S_E(\mathbf{x})\right]^+}_{=\, \lambda(\mathbf{x}, \mathbf{v})}
  \;
  \underbrace{\frac{\left[-\, \mathbf{v}' \cdot \nabla S_E(\mathbf{x})\right]^+}
  {\sum_{\mathbf{v}'' \in \widetilde{\mathcal{V}}} \left[-\, \mathbf{v}'' \cdot \nabla S_E(\mathbf{x})\right]^+}}_{=\, \lambda_{\rm lift}(\mathbf{x}, \mathbf{v}')} \, \forall \mathbf{v},\mathbf{v}'
  \label{eq:fwcd}
\end{equation}
i.e. the product of the event rate $\lambda$ and the lifting probability $\lambda_{\rm lift}$ presented for non-factorised ECMC in Section~\ref{section:irreversible}.  

The event rates and lifting probabilities of both the asymmetric and symmetric lifting schemes of factorised ECMC (which were used to generate the numerical results presented in this paper) are also solutions to the stationarity condition in Eq.~\eqref{eq:stationarity}.  This follows from applying linearity of the Euclidean action to the left-hand side of Eq.~\eqref{eq:stationarity} (i.e. $\mathbf{v}_a \cdot \nabla S_E(\mathbf{x}) = \sum_{j \ne a} v_a \partial_a S_K^{aj}(x_a - x_j) + v_a \partial_a S_V^a(x_a)$) and then translation invariance for the asymmetric case.  For the asymmetric case, ergodicity is ensured by the velocity reversals at potential events.

\subsection{Mean event rate}
\label{app:MeanEventRate}

In our factorised event-chain algorithm, the mean kinetic event rate $\Lambda_K$ is the thermal average of the pairwise kinetic event rates $\lambda_K^{ij} =
\max(0, v \partial_a S_K^{ij}(x_i - x_j))$ defined in Eq.~\eqref{eqn:kinetic_event}, where $S_K^{ij}(x_i - x_j) = m(x_i - x_j)^2 / (2\delta\tau)$ is the pairwise kinetic action for neighbouring particles $i, j \in \mathcal{T}$.  Upon letting $z_i = x_i - x_{i - 1}$ for all $i \in \mathcal{T}$, we can write
\begin{align}
    \Lambda_K &= \langle \lambda_K^{a,a-1} \rangle + \langle \lambda_K^{a+1,a} \rangle = \frac{m}{\hbar\delta\tau} \left(\langle \max(0, v z_a) \rangle + \langle \max(0, - v z_{a + 1}) \rangle \right) = \frac{m}{2\hbar\delta\tau} \left( \langle |v z_a| \rangle + \langle |v z_{a + 1}| \rangle \right) = \frac{m}{\hbar\delta\tau} \langle |v z_a| \rangle \nonumber\\ 
    &= \frac{m|v|}{\hbar\delta\tau} \int_{-\infty}^\infty |z|\frac{1}{\sqrt{2\pi \sigma_z^2}}\exp\left(\frac{-z^2}{2\sigma_z^2}\right)dz = \frac{2m\widetilde{v}_0}{\hbar\delta\tau} \int_{0}^\infty \frac{z}{\sqrt{2\pi \sigma_z^2}}\exp\left(\frac{-z^2}{2\sigma_z^2}\right)dz ,
    \label{eq:MeanEventRate}
\end{align}
where we have used the identity $\max(0, x) = (x + | x |) / 2$ and $\sigma_z^2 = \delta\tau / m$ is the variance of the iid normal random variables $z_i$.  The right-hand side of Eq.~\eqref{eq:MeanEventRate} contains a standard integral and so evaluates to 
\begin{align}
    \Lambda_K = \frac{2m\widetilde{v}_0}{\hbar\delta\tau} \frac{\sigma_z^2}{\sqrt{2\pi \sigma_z^2}} = \frac{2m\widetilde{v}_0}{\hbar\delta\tau} \frac{\sigma_z}{\sqrt{2\pi}} = \frac{\widetilde{v}_0}{\hbar} \sqrt{\frac{2m}{\pi\delta\tau}} = \mathcal{O}\left( N_\tau^{1/2} \right) .
\end{align}
It follows that the total mean event rate $\Lambda \sim N_\tau^{1/2}$ in the large-$N_\tau$ limit, as the kinetic events dominate in this regime.  This large-$N_\tau$ scaling result holds across a broad array of path-integral models.

\subsection{Scaling of IACT in the QHO}
\label{app:VarXbar}

Let $y_i = x_i - \overline{\bf x}$ for all $i \in \mathcal{T}$.  It then follows that 
\begin{equation}
    \sum_i x_i^2 = N\overline{\bf x}^2 + \sum_i y_i^2 
\end{equation}
since $\sum_i y_i = 0$.
\begin{align}
    \Longrightarrow \,\, \frac{S(\mathbf{x})}{\hbar} = \frac{N\delta\tau\, m\omega^2}{2\hbar}\,\overline{\bf x}^2 + \frac{S(\mathbf{y})}{\hbar} = \frac{T m\omega^2}{2\hbar}\,\overline{\bf x}^2 + \frac{S(\mathbf{y})}{\hbar},
\end{align}
where the first equation follows from $y_i - y_j = x_i - x_j$ for all $(i, j) \in \mathcal{T}^2$.  Since $S({\bf y})$ is independent of $\overline{\bf x}$, it then follows that 
\begin{equation}
    \operatorname{Var}(\overline{\bf x}) = \frac{\hbar}{m\omega^2 T} = \mathcal{O}(1) .
    \label{eq:VarianceXbar}
\end{equation}
In factorised ECMC with asymmetric lifting, $\overline{\bf x}$ reverses direction every $\mathcal{O}(N_\tau)$ units of ECMC time in the large-$N_\tau$ limit where the kinetic action dominates.  This is because the velocity is conserved at kinetic events and the ECMC speed of $\overline{\bf x}$ is $\widetilde{v}_0 / N_\tau$.  It follows that $\overline{\bf x}$ crosses its $\mathcal{O}(1)$ width (given in Eq.~\eqref{eq:VarianceXbar}) ballistically in $\mathcal{O}(N_\tau)$ units of ECMC time in the large-$N_\tau$ limit in factorised ECMC with asymmetric lifting, hence $s_{\rm int} \sim N_\tau$.  This scaling argument applies to many other path-integral models via Taylor expansion of the potential energy.

\section{Correlation functions}

\subsection{General solution}

For the QHO, the Euclidean action can be written as 
\begin{align}
  S(\mathbf{x}) = \frac{1}{2}\,\mathbf{x}^{\mathsf T}\mathbf{A}\,\mathbf{x},
\end{align}
where
\begin{equation}
  A_{ij} =
  \begin{cases}
    \dfrac{m}{\delta\tau}\left(2+\omega^2\delta\tau^2\right) & \text{if } i=j, \\[2ex]
    -\dfrac{m}{\delta\tau} & \text{if } j=i\pm1, \\[2ex]
    0 & \text{otherwise.}
  \end{cases}
\end{equation}
If we now let $G_{ij} = \langle x_i x_j\rangle$ for all $i,j \in \mathcal{T}$, we can write 
\begin{align}
  \mathbf{A}\mathbf{G} = \mathbf{I}
\end{align}
as the covariance is $\left(\mathbf{A}^{-1}\right)_{ij}$.  With implicit summation over repeated indices, it then follows that 
\begin{align}
  \mathbf{A}\mathbf{G} = \mathbf{I}
  \quad \Longleftrightarrow\quad
  \delta_{ij} = A_{ik}\,G_{kj} 
\end{align}
\begin{align}
  \Longrightarrow\quad & \delta_{j0} = \frac{m}{\delta\tau}\Big[\left(2+\delta\tau^2\omega^2\right)G_{j,0} - G_{j+1,0} - G_{j-1,0}\Big] \nonumber\\
  \Longrightarrow\quad & G_{j,0} = \frac{G_{j+1,0} + G_{j-1,0}}{2+\delta\tau^2\omega^2} \qquad \forall\, j \neq 0 \nonumber\\
  \Longleftrightarrow\quad & G_{j,0}\left(2+\delta\tau^2\omega^2\right) - G_{j+1,0} - G_{j-1,0} = 0 \qquad \forall\, j \neq 0. \label{eq:RecursionEqn}
\end{align}
Upon enforcing the trial solution $G_{j,0} \propto \lambda^j$ for all $j \in \mathcal{T}$, we now find that 
\begin{align}
  \lambda^2 - \left(2+\delta\tau^2\omega^2\right)\lambda + 1 = 0 \quad \Longrightarrow \quad \lambda_\pm = 1 + \frac{\delta\tau^2\omega^2}{2}
    \pm \sqrt{\left(1+\delta\tau^2\omega^2/2\right)^2 - 1}.
\end{align}
It then follows that 
\begin{align}
  \lambda_+\lambda_-
  = \left(1+\frac{\delta\tau^2\omega^2}{2}\right)^2
    - \left[\left(1+\delta\tau^2\omega^2/2\right)^2 - 1\right]
  = 1
  \quad\Longleftrightarrow\quad
  \lambda_+ = \frac{1}{\lambda_-},
\end{align}
and
\begin{align}
  \lambda_+ + \lambda_- = 2+\delta\tau^2\omega^2 > 0 .
\end{align}
Combining these two results gives 
\begin{align}
  \lambda_\pm + \frac{1}{\lambda_\pm} = 2+\delta\tau^2\omega^2 > 0 , 
\end{align}
i.e. $\lambda_\pm > 0$ and real.  The general solution for $G_{j,0}$ is therefore
\begin{align}
  G_{j,0} = \alpha\, e^{j\delta\tau/\xi_{\rm phys}} + \beta\, e^{-j\delta\tau/\xi_{\rm phys}} \qquad \forall\, j \in \mathcal{T}, \qquad \alpha,\beta \geq 0, 
\end{align}
i.e. $\lambda_\pm = e^{\pm\delta\tau/\xi_{\rm phys}}$, where $\xi_{\rm phys} > 0$ is the physical correlation length along the Euclidean-time dimension.

\subsection{Correlation length}
\label{app:CorrelationLength}

Combining Eq.~\eqref{eq:RecursionEqn} with the trial solution and then setting $\lambda = \lambda_\pm$ gives
\begin{align}
  2+\delta\tau^2\omega^2 = e^{\delta\tau/\xi_{\rm phys}} + e^{-\delta\tau/\xi_{\rm phys}} = 2\cosh\left(\delta\tau/\xi_{\rm phys}\right). \label{eq:PhysCorrLength}
\end{align}
Now
\begin{align}
  & \cosh\left(\frac{\delta\tau}{\xi_{\rm phys}}\right) = 1 + 2\sinh^2\left(\frac{\delta\tau}{2\xi_{\rm phys}}\right) \nonumber\\
  \Longrightarrow\quad & 2+\delta\tau^2\omega^2 = 2\cosh\left(\delta\tau/\xi_{\rm phys}\right) = 2 + 4\sinh^2\left(\frac{\delta\tau}{2\xi_{\rm phys}}\right) \nonumber\\
  \Longrightarrow\quad & \sinh\left(\frac{\delta\tau}{2\xi_{\rm phys}}\right) = \frac{\delta\tau\,\omega}{2} ,
\end{align}
assuming the positive root, as $\delta\tau, \xi_{\rm phys} > 0$.  It then follows that 
\begin{equation}
  \frac{1}{\xi_{\rm phys}} = \frac{2}{\delta\tau}\,\operatorname{arcsinh}\left(\frac{\delta\tau\,\omega}{2}\right).
\end{equation}
Now the lattice correlation length $\xi_{\rm latt}$ is defined by the relation
\begin{align}
  G_{j,0} = \alpha\, e^{j/\xi_{\rm latt}} + \beta\, e^{-j/\xi_{\rm latt}} ,
\end{align}
from which it follows that 
\begin{align}
  \xi_{\rm latt} = \frac{\xi_{\rm phys}}{\delta\tau}
  = \frac{1}{2\operatorname{arcsinh}\left(\delta\tau\,\omega/2\right)} = \frac{1}{2\left[\dfrac{\delta\tau\,\omega}{2} + O(\delta\tau^3)\right]} \sim \frac{1}{\delta\tau\,\omega} \qquad \text{for } \delta\tau\omega \ll 1, 
  \label{eq:DivergentCorrelationLength}
\end{align}
which holds (analogously) to leading order for any symmetric potential energy $V(x)$ by Taylor expansion of $V$, n.b. this Taylor expansion is valid in the continuum-time limit as $S_K$ dominates (inducing decreasing $x_i$ variations along $\mathcal{T}$) in this limit.

\twocolumngrid
\bibliography{bibliography,Faulkner}

\end{document}